\documentclass[prl,twocolumn,superscriptaddress,amsmath,amssymb]{revtex4-2}
\usepackage{graphicx,xcolor}
\usepackage[colorlinks=true,linkcolor=blue,citecolor=blue,urlcolor=blue]{hyperref}

\begin{document}

\title{Universal Two-Photon Dark Point in the Ising Field Theory}

\author{G. F. Mkrtchian}
\email{mkrtchian@ysu.am}
\affiliation{Centre of Strong Fields Physics, Research Institute of Physics, Yerevan State University, Yerevan 0025, Armenia}

\begin{abstract}
Resonant two-photon excitation of the lightest particle of the Ising field theory, driven by modulating the thermal
coupling, vanishes at a universal value of the scaling variable. Matrix-product-state and exact-diagonalization
calculations extrapolated to the continuum place this dark point at $\eta^*=0.2738(1)$, and a pre-registered
truncated free-fermion calculation confirms it. The zero is an exact cancellation between the drive-induced
modulation of the particle's mass and virtual excitation of the higher states, and an expansion about the mass
minimum reproduces it systematically. It is the resonant endpoint of a zero line of the second-order response whose
existence is enforced by Kramers--Wannier duality. Because the amplitude is real, the dark point survives every
perturbation that preserves this reality, and we give its shifts. Exact pulse dynamics show a selective suppression
of the resonant excitation and of its post-pulse signal.
\end{abstract}

\maketitle

\paragraph*{Introduction.}
Can a many-body quantum system remain dark even when an external drive supplies exactly the energy needed to excite
it? A transition amplitude is a sum over intermediate pathways, and pathways of opposite sign can cancel. In atoms
such destructive interference produces Fano minima and dark states~\cite{Fano1961,Fleischhauer2005}, but the
cancellation relies on a particular level scheme. Here we show that in an interacting quantum field theory a resonant
two-photon transition vanishes at a point fixed by the field theory itself: a pure number of the scaling theory,
independent of lattice details.

The setting is the Ising field theory (IFT), the scaling limit of the quantum Ising chain near its critical point with
both a thermal (transverse-field) and a magnetic (longitudinal-field) perturbation. Its particle spectrum, analytic
S-matrix structure and form factors are known in considerable
detail~\cite{Zamolodchikov1989,McCoyWu1978,Delfino2004,FonsecaZamolodchikov2003,FonsecaZamolodchikov2006,DMS1996,DGM2006,Delfino2009,XuZamolodchikov2023,GabaiYin,Zamolodchikov2013};
this established theory is the foundation of our work, not its result. The $E_8$ spectrum at the critical temperature
has been observed in quasi-one-dimensional magnets~\cite{Coldea2010,Zou2021}, bound states of the perturbed chain have
been studied numerically~\cite{Kjall2011}, and two-dimensional coherent spectroscopy, proposed for quantum
magnets~\cite{WanArmitage2019}, has been analyzed as a probe of them~\cite{Sim2023a,Sim2023b}. Recently, modulation
spectroscopy of a Rydberg-atom chain resolved the finite-size spectrum of the Ising conformal field theory, using a
global modulation that couples to the lattice energy density $\varepsilon$~\cite{Sun2026}. We consider the same type
of drive, a modulation of the thermal coupling, in the massive theory. At half the mass of the lightest particle
$A_1$, we ask for the amplitude to create $A_1$ by absorbing two quanta.

We report four results.
(i)~The resonant two-photon amplitude has a zero at a universal value $\eta^*$ of the scaling variable.
Matrix-product-state (MPS) and exact-diagonalization (ED) calculations of lattice chains, extrapolated to the
continuum at fixed physical volume, give $\eta^*_\infty=0.2738(1)$. A pre-registered truncated free-fermion space
(TFFSA) calculation, carried out directly in the continuum, confirms this value.
(ii)~The zero is an exact cancellation between two terms: modulation of the transition frequency by the drive, which
vanishes at the minimum of the lightest mass, and virtual excitation of all higher states. An expansion about the
mass minimum reproduces $\eta^*$ systematically.
(iii)~The dark point is the endpoint of a zero line of the second-order response that Kramers--Wannier duality forces
to exist. Because the amplitude is real, perturbations that preserve this reality shift the zero but cannot remove it.
(iv)~Simulations of finite pulses show the dark resonance in real time, as a selective suppression of the resonant
excitation of $A_1$ and of its post-pulse coherent signal.
The value of $\eta^*$ is universal within the IFT with these perturbations and this drive operator; we do not claim
that it applies to quantum-critical systems in general.

\paragraph*{Universal two-photon dark resonance.}
The IFT Hamiltonian is
\begin{equation}
  H=H_{\rm CFT}+\tau\!\int\!dx\,\varepsilon(x)+h\!\int\!dx\,\sigma(x),\qquad \eta=\tau/|h|^{8/15},
  \label{eq:H}
\end{equation}
with $\langle\varepsilon(x)\varepsilon(0)\rangle=|x|^{-2}$ and $\langle\sigma(x)\sigma(0)\rangle=|x|^{-1/4}$ at
criticality. We study the paramagnetic side $\eta>0$, where $A_1$ is the lightest particle and the next particle $A_2$
is a shallow bound state in the $A_1A_1$ channel [in the convention of Ref.~\cite{FonsecaZamolodchikov2003},
$\eta_{\rm FZ}=-2\pi\eta$]. A weak drive $\delta\tau(t)=A_pf(t)\cos\Omega t$, $f=e^{-t^2/2s^2}$, couples to
$M=\int dx\,\varepsilon$. At second order, the amplitude to create $A_1$ at rest is
\begin{equation}
  \begin{gathered}
  c_1=i\frac{A_p^2}{4}G\sqrt{\pi}\,s\,e^{-(m_1-2\Omega)^2s^2/4},\\
  G=\langle A_1|M(H-E_0-\tfrac{m_1}{2})^{-1}M|0\rangle,
  \end{gathered}
  \label{eq:c1}
\end{equation}
up to corrections of order $(m_1s)^{-2}$ [Supplemental Material (SM), Sec.~S13]. $G$ is evaluated at $\Omega=m_1/2$
for any carrier, because the two absorbed spectral components must sum to $m_1$. In a volume $L$, $G\propto\sqrt L$;
the reduced amplitude $\mathcal A=G\sqrt{m_1/L}$ has a finite infinite-volume limit (units $|h|=1$; volume
$R\equiv L|h|^{8/15}$). The dark point is the zero $\mathcal A(\eta^*)=0$.

\begin{figure*}[t]
  \includegraphics[width=\textwidth]{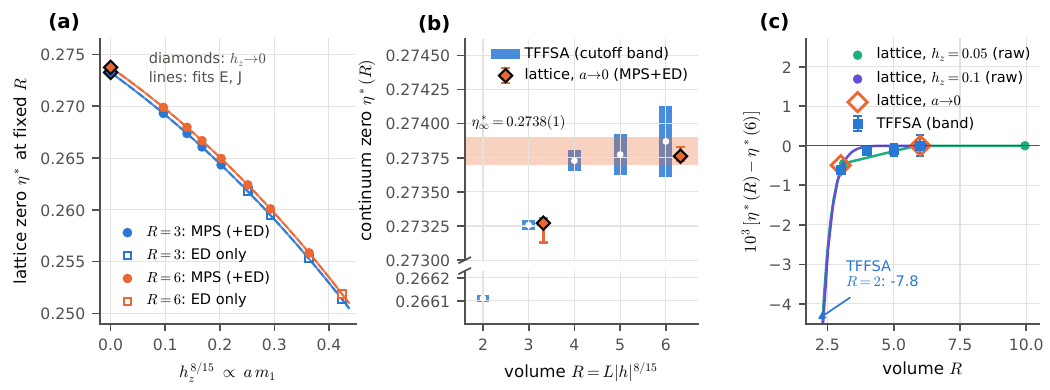}
  \caption{Universal zero and its independent determinations. (a) Lattice zeros interpolated to fixed volume $R=3$
  and 6 vs $h_z^{8/15}\propto am_1$ (filled: MPS, with ED where available; open: ED only), with two adequate continuum
  fits (forms E, J; SM~S7); diamonds: $h_z\to0$ with the range over fit families, error floors and omitted correction
  powers. (b)~Continuum finite-volume zero $\eta^*(R)$: TFFSA production bands (cutoff extrapolated; $R=6$ with
  $\ell\le28$) and the lattice continuum values; shaded: $\eta^*_\infty=0.2738(1)$. (c)~Volume dependence relative to
  $R=6$: raw lattice zeros at fixed $h_z$ (dots: MPS), TFFSA, and the lattice continuum values.}
  \label{fig:1}
\end{figure*}

\paragraph*{Continuum limit from the lattice.}
The chain $H=-\sum_j\sigma^z_j\sigma^z_{j+1}-h_x\sum_j\sigma^x_j-h_z\sum_j\sigma^z_j$ maps onto Eq.~\eqref{eq:H} with
$\eta=C(h_x-1)/h_z^{8/15}$, $C=v^{-7/15}A_c^{-4/15}/\pi=0.2589125$, and $R=N(h_z\sqrt{A_c}/v)^{8/15}$. The constants
are fixed analytically by the velocity $v=2$, the mass relation $m=2\pi\tau$ and the critical amplitude
$A_c=0.6450024$ of $\langle\sigma^z_0\sigma^z_r\rangle$ (SM~S3). We compute the lattice amplitude
$g_2=\langle1|X(H-E_0-\Omega)^{-1}X|0\rangle$, $X=\sum_j\sigma^x_j$ (the lattice image of $M$; SM~S3), on periodic rings
with MPS~\cite{White1992,Schollwock2011,Pippan2010}, which have also been used for real-time scattering in the
IFT~\cite{Jha2025}. The ground state and the zero-momentum one-particle state are obtained by DMRG, and the resolvent
by a positive-definite correction-vector solve~\cite{KuhnerWhite1999,Jeckelmann2002} (SM~S4). Against ED at $N=16$--24
the amplitudes agree to $\le10^{-8}$; signs, momentum and parity of every state are checked (SM~S5). We locate the zero
at $h_z=0.2$--0.0125 for $N$ up to 101, at matched volumes $R\approx3$ and $R\approx6$. The bond-dimension error of each
zero is $\le1.2\times10^{-7}$ (SM~S6).

At fixed $R$ the lattice corrections are expanded in powers of $h_z^{8/15}\propto am_1$ [Fig.~\ref{fig:1}(a)].
Families with three or four correction terms ($h_z^{8/15}$, $h_z^{16/15}$ and one or two of $h_z^{22/15}$,
$h_z^{24/15}$, $h_z^2$) describe all eight lattice spacings with $\chi^2/{\rm dof}\le0.4$ at $R=6$, once an error floor
of $10^{-6}$ is imposed. Their intercepts lie in $[0.27374,0.27378]$. Varying the third power continuously, letting it
float, or replacing it by $h_z^{16/15}\ln h_z$ gives $[0.27373,0.27383]$ (SM~S7). We obtain
\begin{equation}
  \eta^*(R=6)=0.27376\pm0.0001,
  \label{eq:eta6}
\end{equation}
where the error is a conservative allowance for untested correction terms, not a rigorous bound; the spread of the
adequate fits is $\pm3\times10^{-5}$. At fixed lattice spacing the raw zero is independent of volume to better than
$10^{-6}$ between $R=5.8$ and 9.95 ($m_1L=19$--33) [Fig.~\ref{fig:1}(c)], as expected for a resolvent evaluated far
below the two-particle threshold. Assuming this plateau persists in the continuum limit,
$\eta^*_\infty=0.2738\pm0.0001$.

\paragraph*{Independent continuum calculation.}
The TFFSA~\cite{FonsecaZamolodchikov2003} works directly in the continuum. It treats the thermal perturbation exactly,
in the basis of free massive fermions, and truncates only the magnetic one (SM~S2). We carried it out under a
pre-registered analysis plan with procedural blinding: the extrapolation families, adequacy criteria and decision rule
were fixed before the relevant volumes were computed (SM~S8). At $R=3$ it gives $\eta^*=0.27326(4)$, against the lattice
$0.27327\,[0.27313,0.27331]$. At $R=6$ we extended the truncation until the cutoff dependence of $\eta^*$ turned over
(chiral level $\ell\le28$). The production band, $[0.27361,0.27413]$, contains the lattice value, and a two-cutoff
variant with clean convergence gives $[0.27374,0.27379]$ [Fig.~\ref{fig:1}(b)]. TFFSA is flat in $R$ between $R=4$ and
6, which supports the lattice volume plateau. An earlier truncated-conformal-space calculation~\cite{YZ1990,YZ1991}
agreed at $R=3$ but rose above both at $R\ge5$; we attribute this to its ultraviolet extrapolation and do not use it.
As an independent check of the TFFSA pipeline, the same code reproduces the third $\tau$-derivative of the universal
free energy of Ref.~\cite{FonsecaZamolodchikov2003} to $10^{-5}$ (SM~S10). Finally, the ingredients of
the frequency-modulation term below agree between lattice and continuum as $h_z\to0$: at $N=24$ the ratios are $0.990$
for $\langle1|X|0\rangle$, $0.996$ for $\Omega$ and $0.973(21)$ for $\partial_\tau m_1$ (SM~S3).

\paragraph*{Interference mechanism.}
Inserting zero-momentum eigenstates into $G$ and isolating the vacuum and $A_1$ terms gives an exact decomposition.
At $\Omega=m_1/2$ these two terms combine:
\begin{equation}
  \begin{gathered}
  \mathcal A=D+T,\qquad D=\frac{F_1\,\partial_\tau m_1}{\Omega},\\
  T=\sqrt{\frac{m_1}{L}}\sum_{n\ge2}\frac{\langle A_1|M|n\rangle\langle n|M|0\rangle}{E_n-E_0-\Omega},
  \end{gathered}
  \label{eq:DT}
\end{equation}
with $F_1=\langle0|\varepsilon|A_1\rangle$. The disconnected vacuum parts cancel exactly at resonance, and
Hellmann--Feynman turns the diagonal matrix elements into $\partial_\tau m_1$. $D$ is the modulation of the transition
frequency: the drive modulates the mass of $A_1$. $T$ is the virtual excitation of all higher states: the shallow
bound state $A_2$, which is stable at $\eta^*$~\cite{Zamolodchikov2013} but bound by only about 2\% of $m_1$
(SM~S9), and the two-particle continuum
above it. Because $A_2$ is about as large as the box for $R\le6$, only the sum $T$ is volume-independent, and we do not
split it further (SM~S9). In the truncated basis, which depends on $\tau$, we take $\partial_\tau m_1$ from finite
differences of the spectrum; the matrix-element version converges to it as the cutoff is removed (SM~S9).

$D$ vanishes exactly at the minimum $\eta_{\min}=0.2980$ of the lightest mass. $T$ is positive and varies slowly: it
falls from 3.375 to 2.998 between $\eta=0.25$ and 0.30. Over the same range $D$ passes through zero with a slope 18 times
larger ($dD/d\eta=135.9$ against $dT/d\eta=-7.57$; Table~\ref{tab:DT}). The $\eta$ dependence of $\mathcal A$ is
therefore carried by $D$, and the dark point is where $D$ has become negative enough to cancel $T$. To leading order,
\begin{equation}
  \eta^*\simeq\eta_{\min}-\frac{\Omega\,T}{F_1\,\partial_\eta^2m_1}\bigg|_{\eta_{\min}}=0.2741,
  \label{eq:etalin}
\end{equation}
against the direct value 0.2737 at the same volume, so $\eta^*/\eta_{\min}=0.919$. Expanding $D$ and $T$ about
$\eta_{\min}$ to second and third order brings the estimate to within about $1\times10^{-4}$ and a few $\times10^{-6}$ of $\eta^*$,
at every volume and cutoff (SM~S9). The dark point is thus fixed by three properties of the lightest particle (the
position and curvature of its mass minimum, and $F_1$) and one slowly varying number, $T$.

\begin{table}[b]
\caption{Decomposition $\mathcal A=D+T$ (TFFSA, cutoff extrapolated; units $|h|=1$). $R=4$ is the largest volume at
which $T$ itself extrapolates adequately in the cutoff.}
\label{tab:DT}
\begin{ruledtabular}
\begin{tabular}{lcc}
 & $R=3$ & $R=4$\\ \hline
$\eta^*$                                       & 0.27326(4)   & 0.27373(8)\\
$\eta_{\min}$                                  & 0.2969361(2) & 0.2980000(12)\\
$\partial_\eta^2 m_1|_{\eta_{\min}}$           & 31.2494(1)   & 31.3237(1)\\
$D(\eta^*)=-T(\eta^*)$                         & $-3.114(4)$  & $-3.204(4)$\\
$\partial_\eta\mathcal A|_{\eta^*}$            & 129.42(1)    & 129.80(5)\\
$\eta^*/\eta_{\min}$                           & 0.92025(12)  & 0.91855(25)\\
leading-order $\eta^*$, Eq.~\eqref{eq:etalin}  & 0.2736       & 0.2741\\
\end{tabular}
\end{ruledtabular}
\end{table}

\begin{figure}[t]
  \includegraphics[width=\columnwidth]{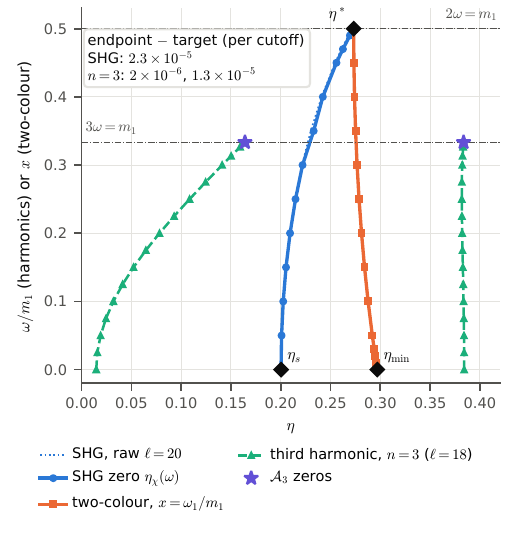}
  \caption{Zero lines in the $(\eta,\text{frequency})$ plane ($R=3$). Blue: zero of the second-harmonic response,
  from the static zero $\eta_s$ (protected by duality) to the dark point $\eta^*$ at $2\omega=m_1$. Orange: two-colour
  dark line, $x=\omega_1/m_1$, from the mass minimum $\eta_{\min}$ to $\eta^*$. Green: the two zeros of the
  third-harmonic response, ending at the three-photon dark points (stars) at $3\omega=m_1$. The vertical axis is
  $\omega/m_1$ for the harmonics and $x$ for the two-colour line. Per-cutoff endpoint differences are
  $\le2.3\times10^{-5}$ (second harmonic) and $\le1.3\times10^{-5}$ (third harmonic). Details of the data in SM~S10.}
  \label{fig:2}
\end{figure}

\paragraph*{A protected zero line.}
Near the critical point the only scale is $m_1\propto|h|^{8/15}$. A drive coupling to $\int\!O$ therefore produces an
$n$-th order response of a density $B$ of the form
\begin{equation}
  \chi^{(n)}=|h|^{\frac{8}{15}[\Delta_B-n(2-\Delta_O)]}\,\Phi^{(n)}_{B;O}\big(\eta,\,\omega_i/m_1\big),
  \label{eq:scaling}
\end{equation}
with a universal function $\Phi$; for $B=O=\varepsilon$ the exponent is $\frac{8}{15}(1-n)$. Lattice amplitudes at
different $h_z$ and equal $R$ collapse onto the continuum curve, with residuals $\propto h_z^{8/15}$ (SM~S7).

The dark point is the endpoint of a zero line of $\Phi^{(2)}$ [Fig.~\ref{fig:2}]. At $h=0$ the theory is free, and
Kramers--Wannier duality ($\varepsilon\to-\varepsilon$, $\tau\to-\tau$) makes the second-order response of the energy
density odd in $\tau$. Its scaling function therefore has opposite signs as $\eta\to\pm\infty$, and at least one
sign-changing zero in $\eta$ is unavoidable. For the static response it lies at $\eta_s=0.20035(1)$. In the
second-harmonic response $\chi^{(2)}(2\omega;\omega,\omega)$ this zero moves continuously with frequency, as a single
crossing at every $\omega$. As $2\omega\to m_1$ it ends exactly at $\eta^*$, where the two-photon pole of $\chi^{(2)}$,
whose residue is $\propto F_1\mathcal A$, vanishes. The existence of the dark point is thus guaranteed by duality; only
its location requires the computation. The same structure holds at third order. The static third-order response has
at least two zeros (Rolle's theorem), and they flow with frequency into the two zeros of the three-photon amplitude,
$\eta\approx0.16$ and $0.385$, which are therefore three-photon dark points (SM~S10). For two-colour
excitation, $\omega_1+\omega_2=m_1$, the zero runs from $\eta_{\min}$ at $\omega_1\to0$ to $\eta^*$ at
$\omega_1=\omega_2$, so $\eta^*$ is where two zero lines meet.

\begin{figure*}[t]
  \includegraphics[width=\textwidth]{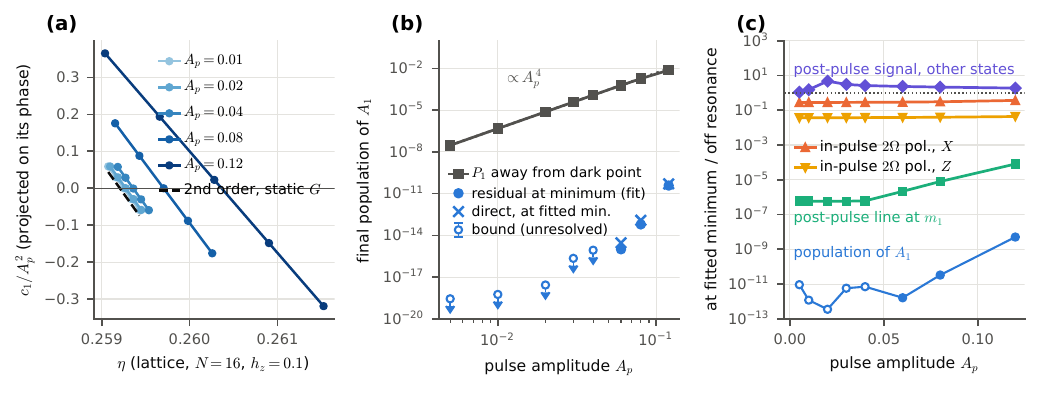}
  \caption{Real-time dark resonance (exact dynamics, $N=16$, $h_z=0.1$, Gaussian pulse of width 3 carrier periods).
  (a)~Final amplitude $c_1/A_p^2$, projected on its constant phase, across the dark point; dashed: second order
  with the static $G$. The zero crossing shifts with $A_p$ (ac Stark effect) but remains a crossing. (b)~$P_1$
  far from the dark point ($\propto A_p^4$) and the residual at the minimum: fit (circles), direct evaluation at
  the fitted minimum (crosses), upper bounds where unresolved (open). (c)~Observables at the minimum relative to the same
  pulse at $h_x=1.27$, all evaluated at the fitted minimum: population of $A_1$, post-pulse coherent line at $m_1$,
  in-pulse $2\Omega$ polarization (pol.) in the $X$ and $Z$ channels, and the post-pulse signal of all other states (open
  circles: upper bounds). Dotted line: ratio 1.}
  \label{fig:3}
\end{figure*}

\paragraph*{Robustness.}
The Hamiltonian and the drive are real in a common basis, so $\mathcal A$ is a real analytic function of $\eta$ and
$\eta^*$ is a simple zero ($\partial_\eta\mathcal A\simeq130$). By the implicit-function theorem, a small perturbation
$\lambda$ that preserves this reality shifts the zero,
$\delta\eta^*=-\lambda\,\partial_\lambda\mathcal A/\partial_\eta\mathcal A$, but does not remove it (SM~S11).
(a)~An admixture $\kappa\!\int\!\sigma$ in the drive moves the zero by $d\eta^*/d\kappa=-0.0440(2)$ ($\kappa$ in units
of $|h|^{7/15}$). On the chain, a longitudinal modulation $\delta h_z=10^{-3}\,\delta h_x$ shifts $\eta^*$ by
$-(3.6$--$6.9)\times10^{-4}$ for $h_z=0.2$--0.05, so the drive must be transverse to $\sim10^{-4}$ to resolve $\eta^*$
at its present precision.
(b)~A finite pulse duration shifts the zero by $+0.0419(1)\,(m_1s)^{-2}$, the continuum counterpart of the bandwidth
term in Eq.~\eqref{eq:shift} below.
(c)~Losses break reality, so the zero becomes a dip of finite depth. Only the part of the excited-state linewidths
$\Gamma_n$ that is not proportional to the excitation energy matters: energy-proportional widths leave the zero exact.
For a uniform width $\Gamma$, $\min_\eta|\mathcal A|\simeq1.0\,\Gamma/m_1$, and the $A_1$ population stays suppressed by
a factor 100 up to $\Gamma/m_1\approx0.3$.

\paragraph*{Real-time dark resonance.}
Real-time dynamics of the doubly perturbed chain has been studied theoretically after quantum quenches, where
confinement appears on the ordered side~\cite{Kormos2017}. We instead drive the paramagnetic side and integrate the
Schr\"odinger equation exactly for rings ($N=16$--20, zero-momentum sector, $h_z=0.1$) driven by
$h_x\to h_x+A_pf(t)\cos\Omega t$, a Gaussian pulse of width $s=3$ carrier periods unless stated (SM~S13).
Away from the dark point the final population $P_1$ of $A_1$ follows Eq.~\eqref{eq:c1}: $P_1\propto A_p^4$ with
local exponent $4.000\pm0.001$ for $A_p\le0.03$ and exact/perturbative ratio 1.003, degrading to 0.97, 0.90
and 0.52 at $A_p=0.06$, 0.08 and 0.12 [Fig.~\ref{fig:3}(b)]. Near the dark point the complex amplitude $c_1$
keeps a fixed phase and passes linearly through zero as a function of $\eta$ [Fig.~\ref{fig:3}(a)], so the depth of the
minimum is set by how precisely $\eta$ is tuned. For $A_p\le0.04$ no residual is resolved:
$P_{\min}/P_1^{\rm far}\lesssim4\times10^{-13}$, with numerical floors at $10^{-18}$--$10^{-17}$ in absolute
population. For $A_p\ge0.06$ a non-cancelling component is resolved (SM~S13). It rises steeply with $A_p$
($P_{\min}/P_1^{\rm far}$ grows by a factor $10^3$--$4\times10^3$ between $A_p=0.06$ and 0.12); the
simulations do not establish a power law for it.

The minimum shifts from the static dark point by
\begin{equation}
  \Delta\eta=a\,(3T_\Omega/s)^2+b\,A_p^2,\qquad a=3.5\times10^{-5},\quad b=0.077,
  \label{eq:shift}
\end{equation}
($T_\Omega=2\pi/\Omega$; rms deviation $1.1\times10^{-5}$ over 15 pulses): a bandwidth correction
$\propto G''/s^2$, whose continuum coefficient is given in (b) above, and an ac Stark shift. The minimum is converged to $10^{-6}$ in time step and integration window.

\paragraph*{What becomes dark.}
The coherent post-pulse oscillation at frequency $m_1$, proportional to $|c_1|$, vanishes with the population
[Fig.~\ref{fig:3}(c)]. The in-pulse polarization at $2\Omega$, which includes the non-resonant virtual response, is only
partly suppressed: to 28--37\% of its off-resonant value in the drive channel $X=\sum\sigma^x$, and to 4\% (3.7--4.3\%)
in the longitudinal channel $Z=\sum\sigma^z$. The post-pulse signal of the other states is not suppressed, and the
residual excitation at the dark point is dominated by $A_2$, reached by a four-photon process ($P_2\approx3\times10^{-11}$
at $A_p=0.04$). The dark resonance thus suppresses the resonant excitation of the lightest particle and its
post-pulse coherent signal; it does not eliminate second-harmonic generation, and other excited states remain
populated. In the continuum the two-photon resonance of the second-harmonic response itself disappears at $\eta^*$,
because its residue is $\propto\mathcal A$.

\paragraph*{Discussion and conclusions.}
The resonant two-photon amplitude of the IFT has a universal zero, $\eta^*_\infty=0.2738(1)$, determined on the
lattice and confirmed by a pre-registered continuum calculation. It is an exact cancellation between modulation of the
transition frequency and virtual excitation of all higher states. The first term vanishes at the mass minimum, the
second varies slowly, and an expansion about $\eta_{\min}$ converges to $\eta^*$. The zero is not accidental. It
terminates a zero line of the second-order response whose existence follows from Kramers--Wannier duality, and the
analogous Rolle zeros of the third-order response terminate on the two three-photon dark points. Since the amplitude
is real, the dark point is shifted, not destroyed, by any reality-preserving perturbation, and only non-uniform losses
turn it into a dip. We expect such duality-protected zero lines in the nonlinear response of other self-dual
perturbed critical points, but have not tested this.

Two limitations remain. First, the continuum calculation reaches $R\le6$; the infinite-volume value rests on the
lattice volume plateau, which TFFSA supports between $R=4$ and 6. Second, the dynamics are for finite rings at one
lattice spacing: they demonstrate the mechanism rather than the universal number. The lattice model is realized
approximately in quasi-one-dimensional Ising magnets near their transverse-field critical
points~\cite{Coldea2010,Zou2021}, where interchain couplings and further perturbations are present. Rydberg chains now
allow energy-density modulation spectroscopy at Ising criticality~\cite{Sun2026}; that experiment works at the critical
point and in linear response, and does not address the massive, doubly perturbed regime or the second-order response
studied here. Observing the dark resonance would require control of $\eta$ at the $10^{-3}$ level, a drive transverse
to $\sim10^{-4}$, and coherent pulses many periods long; we do not assess the feasibility for a specific platform. The
robust experimental signatures are the vanishing of the post-pulse coherent line at $m_1$ while the in-pulse
second-harmonic response persists, and the disappearance of the two-photon resonance from the second harmonic.

\begin{acknowledgments}
This work was supported by the Science Committee of the Republic of Armenia.

\textit{Use of AI tools.} This work made substantive use of Anthropic's Claude models. Claude Code (Anthropic, versions
2.1.345--2.1.350, running Claude Opus 5.5) wrote and ran the numerical code to the author's specifications, including the TFFSA
implementation, the lattice and real-time cross-checks, the fitting and analysis scripts, the figures, and the public data
and code release with its consistency checks. A chat model, Claude Opus 5.5, helped draft the staged analysis
specifications, review intermediate results, and draft and edit the manuscript and Supplemental Material. The author
designed the research and fixed the acceptance criteria of each analysis stage before it was run. The author checked all
results against these criteria and the frozen result files, and takes full responsibility for the content. The stage
specifications, freeze manifests and complete evaluation logs are archived with the data~\cite{IsingDarkPointData}.
\end{acknowledgments}

\paragraph*{Data availability.} The data and code that support the findings of this article are openly
available~\cite{IsingDarkPointData}, including all frozen numerical results, analysis scripts, and figure data
(Supplemental Material, Sec.~S14).


\begin{thebibliography}{12}%
\makeatletter
\providecommand \@ifxundefined [1]{%
 \@ifx{#1\undefined}
}%
\providecommand \@ifnum [1]{%
 \ifnum #1\expandafter \@firstoftwo
 \else \expandafter \@secondoftwo
 \fi
}%
\providecommand \@ifx [1]{%
 \ifx #1\expandafter \@firstoftwo
 \else \expandafter \@secondoftwo
 \fi
}%
\providecommand \natexlab [1]{#1}%
\providecommand \enquote  [1]{``#1''}%
\providecommand \bibnamefont  [1]{#1}%
\providecommand \bibfnamefont [1]{#1}%
\providecommand \citenamefont [1]{#1}%
\providecommand \href@noop [0]{\@secondoftwo}%
\providecommand \href [0]{\begingroup \@sanitize@url \@href}%
\providecommand \@href[1]{\@@startlink{#1}\@@href}%
\providecommand \@@href[1]{\endgroup#1\@@endlink}%
\providecommand \@sanitize@url [0]{\catcode `\\12\catcode `\$12\catcode
  `\&12\catcode `\#12\catcode `\^12\catcode `\_12\catcode `\%12\relax}%
\providecommand \@@startlink[1]{}%
\providecommand \@@endlink[0]{}%
\providecommand \url  [0]{\begingroup\@sanitize@url \@url }%
\providecommand \@url [1]{\endgroup\@href {#1}{\urlprefix }}%
\providecommand \urlprefix  [0]{URL }%
\providecommand \Eprint [0]{\href }%
\providecommand \doibase [0]{https://doi.org/}%
\providecommand \selectlanguage [0]{\@gobble}%
\providecommand \bibinfo  [0]{\@secondoftwo}%
\providecommand \bibfield  [0]{\@secondoftwo}%
\providecommand \translation [1]{[#1]}%
\providecommand \BibitemOpen [0]{}%
\providecommand \bibitemStop [0]{}%
\providecommand \bibitemNoStop [0]{.\EOS\space}%
\providecommand \EOS [0]{\spacefactor3000\relax}%
\providecommand \BibitemShut  [1]{\csname bibitem#1\endcsname}%
\let\auto@bib@innerbib\@empty
\bibitem [{\citenamefont {Fonseca}\ and\ \citenamefont
  {Zamolodchikov}(2003)}]{FonsecaZamolodchikov2003}%
  \BibitemOpen
  \bibfield  {author} {\bibinfo {author} {\bibfnamefont {P.}~\bibnamefont
  {Fonseca}}\ and\ \bibinfo {author} {\bibfnamefont {A.}~\bibnamefont
  {Zamolodchikov}},\ }\href {https://doi.org/10.1023/A:1022147532606}
  {\bibfield  {journal} {\bibinfo  {journal} {J. Stat. Phys.}\ }\textbf
  {\bibinfo {volume} {110}},\ \bibinfo {pages} {527} (\bibinfo {year}
  {2003})}\BibitemShut {NoStop}%
\bibitem [{\citenamefont {Bugrij}(2001)}]{Bugrij2001}%
  \BibitemOpen
  \bibfield  {author} {\bibinfo {author} {\bibfnamefont {A.~I.}\ \bibnamefont
  {Bugrij}},\ }\href@noop {} {\bibinfo {title} {Form factor representation of
  the correlation function of the two dimensional {I}sing model on a cylinder}}
  (\bibinfo {year} {2001}),\ \bibinfo {note} {arXiv:hep-th/0107117}\BibitemShut
  {NoStop}%
\bibitem [{\citenamefont {White}(1992)}]{White1992}%
  \BibitemOpen
  \bibfield  {author} {\bibinfo {author} {\bibfnamefont {S.~R.}\ \bibnamefont
  {White}},\ }\href {https://doi.org/10.1103/PhysRevLett.69.2863} {\bibfield
  {journal} {\bibinfo  {journal} {Phys. Rev. Lett.}\ }\textbf {\bibinfo
  {volume} {69}},\ \bibinfo {pages} {2863} (\bibinfo {year}
  {1992})}\BibitemShut {NoStop}%
\bibitem [{\citenamefont {Schollw{\"o}ck}(2011)}]{Schollwoeck2011}%
  \BibitemOpen
  \bibfield  {author} {\bibinfo {author} {\bibfnamefont {U.}~\bibnamefont
  {Schollw{\"o}ck}},\ }\href {https://doi.org/10.1016/j.aop.2010.09.012}
  {\bibfield  {journal} {\bibinfo  {journal} {Ann. Phys. (N.Y.)}\ }\textbf
  {\bibinfo {volume} {326}},\ \bibinfo {pages} {96} (\bibinfo {year}
  {2011})}\BibitemShut {NoStop}%
\bibitem [{\citenamefont {Jha}\ \emph {et~al.}(2025)\citenamefont {Jha},
  \citenamefont {Milsted}, \citenamefont {Neuenfeld}, \citenamefont
  {Preskill},\ and\ \citenamefont {Vieira}}]{Jha2025}%
  \BibitemOpen
  \bibfield  {author} {\bibinfo {author} {\bibfnamefont {R.~G.}\ \bibnamefont
  {Jha}}, \bibinfo {author} {\bibfnamefont {A.}~\bibnamefont {Milsted}},
  \bibinfo {author} {\bibfnamefont {D.}~\bibnamefont {Neuenfeld}}, \bibinfo
  {author} {\bibfnamefont {J.}~\bibnamefont {Preskill}},\ and\ \bibinfo
  {author} {\bibfnamefont {P.}~\bibnamefont {Vieira}},\ }\href
  {https://doi.org/10.1103/9dxz-k5wb} {\bibfield  {journal} {\bibinfo
  {journal} {Phys. Rev. Res.}\ }\textbf {\bibinfo {volume} {7}},\ \bibinfo
  {pages} {023266} (\bibinfo {year} {2025})}\BibitemShut {NoStop}%
\bibitem [{\citenamefont {Pippan}\ \emph {et~al.}(2010)\citenamefont {Pippan},
  \citenamefont {White},\ and\ \citenamefont {Evertz}}]{PippanWhiteEvertz2010}%
  \BibitemOpen
  \bibfield  {author} {\bibinfo {author} {\bibfnamefont {P.}~\bibnamefont
  {Pippan}}, \bibinfo {author} {\bibfnamefont {S.~R.}\ \bibnamefont {White}},\
  and\ \bibinfo {author} {\bibfnamefont {H.~G.}\ \bibnamefont {Evertz}},\
  }\href {https://doi.org/10.1103/PhysRevB.81.081103} {\bibfield  {journal}
  {\bibinfo  {journal} {Phys. Rev. B}\ }\textbf {\bibinfo {volume} {81}},\
  \bibinfo {pages} {081103} (\bibinfo {year} {2010})}\BibitemShut {NoStop}%
\bibitem [{\citenamefont {K{\"u}hner}\ and\ \citenamefont
  {White}(1999)}]{KuhnerWhite1999}%
  \BibitemOpen
  \bibfield  {author} {\bibinfo {author} {\bibfnamefont {T.~D.}\ \bibnamefont
  {K{\"u}hner}}\ and\ \bibinfo {author} {\bibfnamefont {S.~R.}\ \bibnamefont
  {White}},\ }\href {https://doi.org/10.1103/PhysRevB.60.335} {\bibfield
  {journal} {\bibinfo  {journal} {Phys. Rev. B}\ }\textbf {\bibinfo {volume}
  {60}},\ \bibinfo {pages} {335} (\bibinfo {year} {1999})}\BibitemShut
  {NoStop}%
\bibitem [{\citenamefont {Jeckelmann}(2002)}]{Jeckelmann2002}%
  \BibitemOpen
  \bibfield  {author} {\bibinfo {author} {\bibfnamefont {E.}~\bibnamefont
  {Jeckelmann}},\ }\href {https://doi.org/10.1103/PhysRevB.66.045114}
  {\bibfield  {journal} {\bibinfo  {journal} {Phys. Rev. B}\ }\textbf {\bibinfo
  {volume} {66}},\ \bibinfo {pages} {045114} (\bibinfo {year}
  {2002})}\BibitemShut {NoStop}%
\bibitem [{\citenamefont {Pozsgay}\ and\ \citenamefont
  {Tak{\'a}cs}(2008{\natexlab{a}})}]{PozsgayTakacs2008a}%
  \BibitemOpen
  \bibfield  {author} {\bibinfo {author} {\bibfnamefont {B.}~\bibnamefont
  {Pozsgay}}\ and\ \bibinfo {author} {\bibfnamefont {G.}~\bibnamefont
  {Tak{\'a}cs}},\ }\href {https://doi.org/10.1016/j.nuclphysb.2007.06.027}
  {\bibfield  {journal} {\bibinfo  {journal} {Nucl. Phys. B}\ }\textbf
  {\bibinfo {volume} {788}},\ \bibinfo {pages} {167} (\bibinfo {year}
  {2008}{\natexlab{a}})}\BibitemShut {NoStop}%
\bibitem [{\citenamefont {Pozsgay}\ and\ \citenamefont
  {Tak{\'a}cs}(2008{\natexlab{b}})}]{PozsgayTakacs2008b}%
  \BibitemOpen
  \bibfield  {author} {\bibinfo {author} {\bibfnamefont {B.}~\bibnamefont
  {Pozsgay}}\ and\ \bibinfo {author} {\bibfnamefont {G.}~\bibnamefont
  {Tak{\'a}cs}},\ }\href {https://doi.org/10.1016/j.nuclphysb.2007.07.008}
  {\bibfield  {journal} {\bibinfo  {journal} {Nucl. Phys. B}\ }\textbf
  {\bibinfo {volume} {788}},\ \bibinfo {pages} {209} (\bibinfo {year}
  {2008}{\natexlab{b}})}\BibitemShut {NoStop}%
\bibitem [{\citenamefont {Zamolodchikov}(2013)}]{Zamolodchikov2013}%
  \BibitemOpen
  \bibfield  {author} {\bibinfo {author} {\bibfnamefont {A.}~\bibnamefont
  {Zamolodchikov}},\ }\href@noop {} {\bibinfo {title} {Ising spectroscopy {II}:
  Particles and poles at {$T>T_c$}}} (\bibinfo {year} {2013}),\ \bibinfo {note}
  {arXiv:1310.4821}\BibitemShut {NoStop}%
\bibitem [{\citenamefont {Mkrtchian}(2026)}]{IsingDarkPointData}%
  \BibitemOpen
  \bibfield  {author} {\bibinfo {author} {\bibfnamefont {G.~F.}\ \bibnamefont
  {Mkrtchian}},\ }\href {https://doi.org/10.5281/zenodo.25567397} {\bibinfo
  {title} {Universal two-photon dark point in the {I}sing field theory: code,
  frozen results and figure data}},\ \bibinfo {howpublished} {Zenodo, dataset}
  (\bibinfo {year} {2026}),\ \bibinfo {note} {version v1.0-submission,
  doi:10.5281/zenodo.25567397}\BibitemShut {NoStop}%
\end{thebibliography}%


\begin{thebibliography}{99}
\bibitem{Fano1961} U. Fano, Phys. Rev. \textbf{124}, 1866 (1961).
\bibitem{Fleischhauer2005} M. Fleischhauer, A. Imamoglu, and J. P. Marangos, Rev. Mod. Phys. \textbf{77}, 633 (2005).
\bibitem{Zamolodchikov1989} A. B. Zamolodchikov, Int. J. Mod. Phys. A \textbf{4}, 4235 (1989).
\bibitem{McCoyWu1978} B. M. McCoy and T. T. Wu, Phys. Rev. D \textbf{18}, 1259 (1978).
\bibitem{Delfino2004} G. Delfino, J. Phys. A \textbf{37}, R45 (2004).
\bibitem{FonsecaZamolodchikov2003} P. Fonseca and A. Zamolodchikov, J. Stat. Phys. \textbf{110}, 527 (2003),
  arXiv:hep-th/0112167.
\bibitem{FonsecaZamolodchikov2006} P. Fonseca and A. Zamolodchikov, arXiv:hep-th/0612304 (2006).
\bibitem{DMS1996} G. Delfino, G. Mussardo, and P. Simonetti, Nucl. Phys. B \textbf{473}, 469 (1996).
\bibitem{DGM2006} G. Delfino, P. Grinza, and G. Mussardo, Nucl. Phys. B \textbf{737}, 291 (2006).
\bibitem{Delfino2009} G. Delfino, in \emph{New Trends in Mathematical Physics} (Springer, Dordrecht, 2009),
  pp. 173--185, arXiv:hep-th/0703288.
\bibitem{XuZamolodchikov2023} H.-L. Xu and A. Zamolodchikov, J. High Energy Phys. \textbf{08} (2023) 161,
  arXiv:2304.07886.
\bibitem{GabaiYin} B. Gabai and X. Yin, J. High Energy Phys. \textbf{10}, 168 (2022).
\bibitem{Zamolodchikov2013} A. Zamolodchikov, \emph{Ising spectroscopy II: Particles and poles at $T>T_c$},
  arXiv:1310.4821 (2013).
\bibitem{Coldea2010} R. Coldea \emph{et al.}, Science \textbf{327}, 177 (2010).
\bibitem{Zou2021} H. Zou \emph{et al.}, Phys. Rev. Lett. \textbf{127}, 077201 (2021).
\bibitem{Kjall2011} J. A. Kj\"all, F. Pollmann, and J. E. Moore, Phys. Rev. B \textbf{83}, 020407 (2011).
\bibitem{WanArmitage2019} Y. Wan and N. P. Armitage, Phys. Rev. Lett. \textbf{122}, 257401 (2019).
\bibitem{Sim2023a} G. Sim, J. Knolle, and F. Pollmann, Phys. Rev. B \textbf{107}, L100404 (2023).
\bibitem{Sim2023b} G. Sim, F. Pollmann, and J. Knolle, Phys. Rev. B \textbf{108}, 134423 (2023).
\bibitem{Sun2026} X. Sun \emph{et al.}, Nature \textbf{657}, 98 (2026).
\bibitem{White1992} S. R. White, Phys. Rev. Lett. \textbf{69}, 2863 (1992).
\bibitem{Schollwock2011} U. Schollw\"ock, Ann. Phys. (N.Y.) \textbf{326}, 96 (2011).
\bibitem{Pippan2010} P. Pippan, S. R. White, and H. G. Evertz, Phys. Rev. B \textbf{81}, 081103 (2010).
\bibitem{Jha2025} R. G. Jha, A. Milsted, D. Neuenfeld, J. Preskill, and P. Vieira, Phys. Rev. Res. \textbf{7},
  023266 (2025).
\bibitem{KuhnerWhite1999} T. D. K\"uhner and S. R. White, Phys. Rev. B \textbf{60}, 335 (1999).
\bibitem{Jeckelmann2002} E. Jeckelmann, Phys. Rev. B \textbf{66}, 045114 (2002).
\bibitem{YZ1990} V. P. Yurov and A. B. Zamolodchikov, Int. J. Mod. Phys. A \textbf{5}, 3221 (1990).
\bibitem{YZ1991} V. P. Yurov and A. B. Zamolodchikov, Int. J. Mod. Phys. A \textbf{6}, 4557 (1991).
\bibitem{Kormos2017} M. Kormos, M. Collura, G. Tak\'acs, and P. Calabrese, Nat. Phys. \textbf{13}, 246 (2017).
\bibitem{IsingDarkPointData} G. F. Mkrtchian, \emph{Universal two-photon dark point in the Ising field theory: code, frozen
  results and figure data}, version v1.0-submission (Zenodo, 2026), doi:10.5281/zenodo.25567397 [dataset].
\end{thebibliography}
\end{document}


\sloppy
\title{Supplemental Material: Universal Two-Photon Dark Point in the Ising Field Theory}
\author{G. F. Mkrtchian}
\email{mkrtchian@ysu.am}
\affiliation{Centre of Strong Fields Physics, Research Institute of Physics, Yerevan State University, Yerevan 0025, Armenia}
\maketitle
\tableofcontents

\bigskip
\noindent\textbf{Overview.} Sections~\ref{sec:conv}--\ref{sec:lat} define the field theory, the truncated free-fermion
space approach (TFFSA) with its cutoff extrapolation, and the lattice--continuum normalization.
Sections~\ref{sec:mps}--\ref{sec:conv-mps} describe the matrix-product-state (MPS) calculation, its validation against
exact diagonalization (ED) and its convergence. Section~\ref{sec:cont} gives the matched-volume continuum
extrapolations, with alternative fits, residuals, omitted-power tests and the data collapse of the amplitude, and
Sec.~\ref{sec:xcheck} the pre-registered TFFSA cross-check. Section~\ref{sec:mech} contains the decomposition
$\Am=D+T$, Sec.~\ref{sec:scaling} the scaling of the nonlinear response and its zero lines, and Sec.~\ref{sec:robust}
the robustness of the dark point. Section~\ref{sec:budget} gives the uncertainty budget, Sec.~\ref{sec:pul} the
finite-pulse calculations and Sec.~\ref{sec:repro} reproducibility information.

\section{Conventions and normalizations}
\label{sec:conv}

\begin{itemize}
\item \textbf{Field theory.} $H=H_{\rm CFT}+\tau\int\eps+h\int\sigma$ on a circle of circumference $L$ (or the line). CFT normalization $\langle\eps(x)\eps(0)\rangle=|x|^{-2}$, $\langle\sigma(x)\sigma(0)\rangle=|x|^{-1/4}$, so that at $h=0$ the fermion mass is $m=2\pi|\tau|$. We use $|h|=1$ units; then $L$, $m_a$ and $\tau=\eta$ are numbers, and $m_1\simeq3.06$ near $\etas$. The dimensionless volume is $R\equiv L|h|^{8/15}$ ($=L$ in these units); $m_1L\simeq3.06R$. $\eta>0$ is the paramagnetic (high-temperature) side. With the action normalization of Fonseca and Zamolodchikov~\cite{FonsecaZamolodchikov2003}, $\eta_{\rm FZ}=-2\pi\eta$. Their estimate $\eta_{\rm FZ}=-2.09(4)$ [Eq.~(6.1) of Ref.~\cite{FonsecaZamolodchikov2003}] for the disappearance of $A_2$ corresponds to $\eta=0.333(6)$, consistent with our observation that $A_2$ is bound at $\eta=0.30$ and absent for $L\le12$ at $\eta=0.35$. On this side $A_1$ is the lightest particle of the massive theory and $A_2$ a shallow bound state in the $A_1A_1$ channel; we do not use the language of confined kinks (``mesons''), which applies to the ordered side $\eta<0$.
\item \textbf{Drive and amplitude.} $\delta\tau(t)=A_pf(t)\cos\Omega t$ couples to $M=\int_0^L\eps\,\dd x$. $G=\me{A_1}{M(H-E_0-\Omega)^{-1}M}{0}$ at $\Omega=m_1/2$, phased so that $\me{A_1}{M}{0}>0$. Reduced amplitude $\Am=G\sqrt{m_1/L}$.
\item \textbf{States.} Infinite volume: $\langle\theta|\theta'\rangle=2\pi\delta(\theta-\theta')$. Finite volume: unit-normalized eigenstates. Form factors $F_1=\me{0}{\eps(0)}{A_1(\theta)}$, $F_{2b}=\me{0}{\eps}{A_2}$, $F_{12}=\me{A_1(0)}{\eps}{A_2(0)}$, $F_2(\theta)=\me{0}{\eps}{A_1(\theta)A_1(-\theta)}$, $F_3(\theta)=\me{A_1(0)}{\eps}{A_1(\theta)A_1(-\theta)}$; $\Theta=2\theta$.
\item \textbf{Zeros.} $\etas(R)$ denotes the zero of $\Am$ at finite volume $R$ in the continuum (cutoff $\ell\to\infty$ for TFFSA, $h_z\to0$ at fixed $R$ for the lattice); $\etas_\infty=\lim_{R\to\infty}\etas(R)$. A \emph{raw lattice zero} is the zero at given $(h_z,N)$, converted with Eq.~\eqref{eq:Cconv} but not extrapolated.
\item \textbf{TFFSA.} The continuum calculation (Sec.~\ref{sec:tffsa}) uses the free-fermion basis of Fonseca and Zamolodchikov~\cite{FonsecaZamolodchikov2003}: $H=H_{\rm FF}(m)+h\int\sigma$ with fermion mass $m=|m_{\rm FZ}|=2\pi\eta$, $m_{\rm FZ}=-2\pi\eta$ (their $m>0$ is the low-temperature side). Neveu--Schwarz (NS) momenta $p=2\pi k/L$, $k\in\mathbb Z+\frac12$; Ramond (R) momenta $p=2\pi n/L$, $n\in\mathbb Z$. On the paramagnetic side the physical space is NS with even fermion number $\oplus$ R with odd fermion number; the vacuum is in NS and $A_1$ is, at small $mL$, the R zero-mode state. Units $|h|=1$, $R=L|h|^{8/15}$, as above; the drive is $M=\partial H/\partial\tau=2\pi\,\partial H_{\rm FF}/\partial m$.
\item \textbf{Lattice.} $H=-\sum\sigma^z_j\sigma^z_{j+1}-h_xX-h_zZ$, $X=\sum\sigma^x_j$, $Z=\sum\sigma^z_j$; the drive is $h_x\to h_x+\lambda(t)$, i.e.\ $V=-\lambda(t)X$. $\eta_{\rm FT}=C\,\eta_{\rm lat}$, $\eta_{\rm lat}=(h_x-1)/h_z^{8/15}$ (Sec.~\ref{sec:lat}).
\end{itemize}
\section{TFFSA construction and cutoff extrapolation}
\label{sec:tffsa}
The continuum amplitude is computed with the truncated free-fermion space approach (TFFSA) of Fonseca and
Zamolodchikov~\cite{FonsecaZamolodchikov2003}. The thermal perturbation is treated exactly, through the free massive
Majorana fermion; only the magnetic perturbation $h\int\sigma$ is truncated. All formulas below were checked symbol by
symbol against Ref.~\cite{FonsecaZamolodchikov2003}, and the leg factors and sector energies also against
Ref.~\cite{Bugrij2001}.

\emph{Basis and truncation.} States are Fock states of the massive fermion on the circle, in the NS and R sectors of
Sec.~\ref{sec:conv}, with zero total momentum; on the paramagnetic side the physical space is NS (even fermion number)
$\oplus$ R (odd fermion number). We use the level truncation of Ref.~\cite{FonsecaZamolodchikov2003}, $\sum_i|k_i|\le2\ell$
over the mode labels. It gives 487 states at $\ell=10$ and 1186 at $\ell=12$, the numbers quoted there. Each level is a
complete shell, so the cutoff dependence is smooth in $\ell$; we use the effective cutoff $E_{\rm cut}=4\pi\ell/L$, the
massless energy of the top shell. Spatial parity acts without sign in the rephased convention below; $A_1$ and $A_2$
are parity even. For the largest cutoffs ($\ell\ge19$) we work in the parity-even sector, which reproduces the full basis to
$\le10^{-13}$ for the spectral amplitude and $m_1$ ($\le4\times10^{-13}$ with MINRES) (checked at $\ell=12$, 16, 18). The production ladders run to $\ell=24$ (parity-even
dimension $5.2\times10^4$) and, at $R=6$, to $\ell=28$ ($1.8\times10^5$).

\emph{Hamiltonian.} $H=H_{\rm FF}(m)+hV$, $V=\int\sigma$. $H_{\rm FF}$ is diagonal, with the sector energies of
Ref.~\cite{FonsecaZamolodchikov2003} [Eq.~(2.9)]; the bulk term $L\,m^2\log m^2/8\pi$, common to both sectors, is dropped.
The matrix elements of $\sigma$ between NS and R states are those of Ref.~\cite{FonsecaZamolodchikov2003}
[Eqs.~(2.12)--(2.19)]: the product of $\bar s\,m^{1/8}$, the volume factor $S(L)$, a leg factor
$g(\theta)=e^{\kappa(\theta)}/\sqrt{mL\cosh\theta}$ for each R particle and $\tilde g(\theta)=e^{-\kappa(\theta)}/\sqrt{mL\cosh\theta}$
for each NS particle, and the Cauchy-type determinant $F_{K,N}$, with
$\kappa(\theta)=\int\frac{d\theta'}{2\pi}\frac{1}{\cosh(\theta-\theta')}\log\frac{1-e^{-mL\cosh\theta'}}{1+e^{-mL\cosh\theta'}}$.
$\kappa$ and $S(L)$ are computed by two independent quadratures each. The overall phase $i^{[(K+N)/2]}$ of these elements is
removed by rephasing the NS and R states, after which $H$ is a real symmetric matrix.

\emph{Drive.} $H_{\rm FF}$ is linear in $m$, so $M=\partial H/\partial\tau=2\pi\,\partial H_{\rm FF}/\partial m$ is the
fermion mass bilinear,
\begin{equation}
M=2\pi\Big[\sum_j\frac{m}{\omega_j}\,n_j+\sum_{k>0}c_s\,\frac{k}{\omega_k}\big(b_k^\dagger b_{-k}^\dagger+b_{-k}b_k\big)+D_s\Big],\qquad |c_s|=1,
\end{equation}
with the R zero mode contributing $n_0$ and $D_s=\partial_mE_s$ the sector-energy derivative ($s$ = NS, R). The
normalization $|c_s|=1$ follows from the exact second-order sum rule for $\partial_m^2E_{\rm vac}$, and the relative sector
term $D_R-D_{NS}$ is physical. The rephasing multiplies the pair terms by $\mp i$, so their signs relative to the $\sigma$
elements, $(c_{NS},c_R)\in\{\pm1\}^2$, are not fixed by the Fock construction. They were fixed by test:
an exact identity for the $m$-derivative at $h=0$ selects $(c_{NS},c_R)=(-1,-1)$ uniquely (residual $\le10^{-10}$; the
other three combinations fail by $10^{-2}$ to $2$), and at $h\neq0$ the truncated Hellmann--Feynman identity
(below) holds to $\le1.4\times10^{-13}$ with these signs and fails by $0.26$--$0.94$ with any other choice. At small
$mL$, $\langle A_1|M|A_1\rangle-\langle0|M|0\rangle\to\pi$, the conformal value $2\pi C_{\sigma\sigma\varepsilon}$.

\emph{Truncated Hellmann--Feynman.} The basis depends on $\tau$, so at finite cutoff the derivative of a truncated
eigenvalue differs from the matrix element of the truncated $M$. The difference is exactly the out-of-space term
(verified to $\le4\times10^{-13}$); it is a truncation effect of order $E_{\rm cut}^{-1}$, the $\varepsilon\times\sigma\to\sigma$
term of the operator product expansion, with a state dependence $\propto\langle n|\!\int\!\sigma|n\rangle$. A
renormalized drive that removes it analytically was tested and did not meet its pre-registered convergence criterion;
production therefore uses the unrenormalized $M$, and the $E_{\rm cut}^{-1}$ term is part of the extrapolation.
Section~\ref{sec:mech} uses the same identity for the decomposition $\Am=D+T$.

\emph{Validation.} Before any production run: the state counts above; the massless limits of the sector energies;
the leg factors against Ref.~\cite{Bugrij2001}; and an independent conformal-basis implementation. For the latter, the
$\sigma$ elements in the massive basis were compared with those of a massless (conformal) fermion-basis code on 1085
elements with $K>0$, $N\ge3$: the deviation is proportional to $mL$, and its linear extrapolation to $mL=0$ is
$7\times10^{-13}$; the relative signs factorize state by state. The amplitude is computed with MINRES at
$\Omega=m_1/2$, with an independent adjoint estimate and, for dense cases, the full spectral sum; residuals are
$\le7\times10^{-13}$ (MINRES) and $\le2.3\times10^{-13}$ (eigensolver) at every production root, and no root was
flagged by the adjoint check ($|G-G_{\rm adj}|\le7.4\times10^{-12}$ on the Stage 8 rungs).

\emph{Cutoff extrapolation.} At fixed $R$ the zero $\etas(\ell)$ is fitted with
$\etas(E_{\rm cut})=\etas+\sum_kc_kE_{\rm cut}^{-a_k}$. The exponents follow from dimension counting of the counterterms:
$a=1$ from the drive ($\varepsilon\times\sigma\to\sigma$), $7/4$ and $11/4$ from the spectrum ($\sigma\times\sigma\to1$,
$\varepsilon$), and $2$ from the $O(m)$ correction to the drive term. The pre-registered families for the unrenormalized
drive are F1 $\{1,7/4,11/4\}$, F4 $\{1,11/4\}$, F5 $\{1,2,11/4\}$ and Fx $\{a,11/4\}$ with $a$ free. Each is fitted with
$\ell_{\rm min}\in\{10,13,16\}$ up to the largest $\ell$, with per-point error $\max(\sigma_{\rm root},10^{-6})$. A fit is
adequate if $\chi^2/{\rm dof}<3$ with at least three degrees of freedom. The band is $[\min,\max]$ of the intercepts of
all adequate fits; it is quoted as a spread, not a confidence interval. If no fit is adequate the result is reported as
``no adequate fit'', with no fallback. The same rule is used for every cutoff-extrapolated TFFSA number in this
Supplemental Material.
\section{Lattice--continuum normalization}
\label{sec:lat}
Matching $H_{\rm lat}\simeq e_0N+vH_{\rm IFT}$ with $v=2$ (finite-size CFT gaps give $2.0010$ and $1.9979$ at $N=20$ for the $\sigma$ and $\eps$ levels), $m_{\rm lat}=2|h_x-1|=v\,m_{\rm IFT}$, $m_{\rm IFT}=2\pi|\tau|$, so that $\tau=(h_x-1)/(\pi v)$. With $\sigma^z_j\simeq\sqrt{A_c}\,\sigma(x)$, where $A_c=\lim r^{1/4}\langle\sigma^z_0\sigma^z_r\rangle_{\rm crit}=\ee^{1/4}2^{1/12}A_{\rm G}^{-3}=0.6450024$ (Toeplitz determinant at $r=512$ agrees to $10^{-7}$), we get $h=h_z\sqrt{A_c}/v$ and
\begin{equation}
C=\eta_{\rm FT}/\eta_{\rm lat}=v^{-7/15}A_c^{-4/15}/\pi=0.25891255,\qquad R=N\Big(\frac{h_z\sqrt{A_c}}{v}\Big)^{8/15}.
\label{eq:Cconv}
\end{equation}
We re-derived this numerically from the definitions; it agrees with direct evaluation to machine precision. Normalization-dependent ingredients are $v$, $A_c$, the $\eps$ normalization (which fixes $m=2\pi\tau$), and the sign of $\eps$ (which fixes the paramagnetic sign). The same matching gives $X_{\rm lat}\simeq{\rm const}-\pi^{-1}\int\eps$, hence $G_{\rm lat}=-(N/\pi)G$ at leading order; the volume is $L=N\,h^{8/15}$ in $|h|=1$ units. The leading lattice correction to the zero is $\propto h_z^{8/15}\propto am_1$: a fit with this term alone has rms $10^{-6}$, versus $10^{-4}$ with $h_z^{16/15}$ alone.

\emph{Zeros at fixed volume.} The earlier ED-only extrapolation ($N\le24$, $h_z=0.05$--$0.2$, leave-one-out spreads $\le10^{-3}$) is superseded by the MPS calculation of Secs.~\ref{sec:mps}--\ref{sec:cont}, which extends the same procedure to $N=101$ and $h_z=0.0125$. The lattice probe is $X=\sum_j\sigma^x_j$; the zero does not depend on its normalization or on the additive constant in $X\simeq{\rm const}-\pi^{-1}M$, because the latter cancels exactly at resonance (Sec.~\ref{sec:mech}).

\emph{Signed amplitudes.} For each lattice point we compute the TFFSA value at the same $R=N(h_z\sqrt{A_c}/v)^{8/15}$ and extrapolate the lattice/TFFSA ratio to $h_z\to0$. At $N=24$: $X_{10}$: $0.9904(11)$; $\Omega$: $0.996(8)$; $\partial_\tau m_1$: $0.973(21)$ (central difference at $\eta=0.25$). Together these give $0.967(21)$ for the frequency-modulation term. The full slope ratio $[G(0.30)-G(0.25)]$ is $0.935(16)$ at $N=12$ and $0.985(46)$ at $N=16$. At $N=20$ and $24$ ($R\gtrsim3.6$) the TFFSA extrapolation at fixed $\eta$ is not adequate for $\ell\le20$ (no adequate fit).
\section{MPS algorithm and correction-vector method}
\label{sec:mps}
\emph{Target.} On a periodic ring of $N$ sites with $H=-\sum_j\sigma^z_j\sigma^z_{j+1}-h_x\sum_j\sigma^x_j-h_z\sum_j\sigma^z_j$ we compute
\begin{equation}
g_2=s\,\me{1}{X(H-E_0-\Omega)^{-1}X}{0},\qquad \Omega=\tfrac12(E_1-E_0),\quad s={\rm sign}\,\me{1}{X}{0},
\end{equation}
the same observable and sign convention as the exact diagonalization (ED) of Sec.~\ref{sec:lat}. $\ket{1}$ is the zero-momentum, reflection-even one-particle state $A_1$.

\emph{Representation.} Real open-boundary matrix product states (MPS)~\cite{White1992,Schollwoeck2011} (for an MPS study of real-time scattering in the IFT, see Ref.~\cite{Jha2025}) with a periodic matrix product operator of bond dimension 4 (the bond $\sigma^z_{N-1}\sigma^z_0$ is carried by one MPO channel)~\cite{PippanWhiteEvertz2010}. The steps are:
\begin{enumerate}
\item $\ket{0}$: two-site DMRG.
\item $\ket{1}$: ground state of $H+w\ket{0}\bra{0}$ with $w$ larger than the gap.
\item Correction vector~\cite{KuhnerWhite1999,Jeckelmann2002}: solve $(H-z+wP_0)\ket{x}=Q X\ket{0}$, with $z=E_0+\Omega$, $P_0=\ket{0}\bra{0}$ and $Q=1-P_0$. On the range of $Q$ the operator obeys $H-z\ge m_1/2>0$, because the resolvent is evaluated half-way to the first excited state. The linear problem is therefore positive definite and is solved variationally with two-site sweeps and local conjugate gradients (MINRES as fallback).
\item Amplitude: $g_2=s[X_{10}X_{00}/(-\Omega)+\me{1}{X}{x}]$. The $n=0$ term of the spectral sum is explicit, so the correction vector never contains the singular direction.
\end{enumerate}
Truncation uses a discarded-weight threshold $\le10^{-15}$. A threshold of $10^{-12}$ left errors of $\sim10^{-8}$ in $g_2$.

\emph{Diagnostics at every point.}
\begin{itemize}
\item Energy variances of $\ket{0}$ and $\ket{1}$.
\item Translation and reflection eigenvalues $\langle T\rangle$, $\langle P\rangle$ of both states; $\ket{1}$ must have $K=0$ and even parity.
\item Orthogonality $|\langle0|1\rangle|<10^{-7}$; a run that violates it aborts.
\item An independent adjoint estimate $s[X_{10}X_{00}/(-\Omega)+\me{y}{QX}{0}]$ with $(H-z+wP_0)\ket{y}=QX\ket{1}$. Its difference from the direct estimate is second order in the solver error and serves as the resolvent-residual check.
\item A bond-dimension ladder at every root.
\end{itemize}

\emph{Roots.} Brent's method in $h_x$ at $\chi_{\rm main}=96$ (128 for $N\ge100$), with warm-started MPS and a wide bracket $\eta\in[0.20,0.32]$ (for $h_z=0.0125$, $[0.265,0.275]$ from the lattice $h_z$ trend). The root is then re-evaluated at a higher $\chi$ (128 or 192) and shifted with the local slope; the shift is the quoted bond-dimension error.

\emph{Pitfall: bond-dimension collapse under periodic boundary conditions.} With the discarded-weight cutoff active from the first sweep, cold two-site sweeps on a ring can collapse the bond dimension (to $\chi=14$ at $N=80$) before long-range correlations build up. The result is a non-translation-invariant state $0.06$ too high in energy, with $\langle T\rangle=0.990$ and $\langle0|1\rangle=0.02$. It was caught by the orthogonality gate and the $T$ check. Cold starts now use two warm-up sweeps at fixed $\chi$ without cutoff, and two independent random initial states, keeping the lower energy. All accepted roots satisfy $|\langle T\rangle-1|\le10^{-11}$, $|\langle P\rangle-1|\le10^{-14}$ and variances $\le10^{-8}$.

\section{Validation against exact diagonalization}
\label{sec:val}
\begin{figure}[h]
\includegraphics[width=0.55\linewidth]{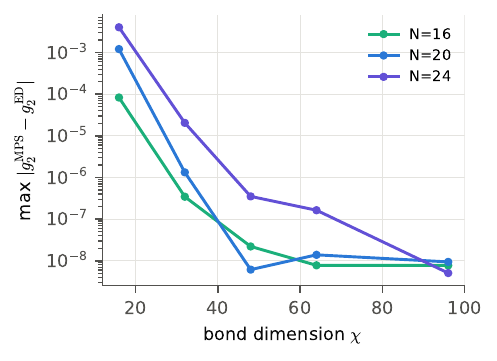}
\caption{Largest deviation of the MPS amplitude from ED at $h_z=0.05$ vs bond dimension, for $N=16,20,24$ (rings).}
\label{fig:val}
\end{figure}

At $h_z=0.05$ and $N=16,20,24$ we compare $g_2$ at three points per $N$: the ED zero $h_x^*$ and $h_x^*\mp0.02\,h_z^{8/15}$, where $|g_2|\approx0.2$. Table~\ref{tab:val} lists the maximal deviations. For $\chi\ge64$--$96$ the agreement is $\le1.6\times10^{-7}$, and $5$--$9\times10^{-9}$ at the largest $\chi$. This floor does not decrease with $\chi$ and is consistent with the ED solver tolerances (eigensolver $10^{-12}$, MINRES $10^{-13}$); with $\partial g_2/\partial h_x\approx-40$ it corresponds to $\delta h_x\approx2\times10^{-10}$. Before the ring tests, MPS was compared with dense diagonalization of the full $2^N$ space at $N=8,10$ (periodic and open), with agreement $10^{-10}$--$10^{-13}$. Signs, $K=0$ and even parity agree in every case (Fig.~\ref{fig:val}).

\begin{table}[h]
\caption{MPS vs ED at $h_z=0.05$ (maxima over three points per $N$): amplitude, gap, adjoint$-$direct difference, variance of $\ket{1}$, and $|\langle T\rangle-1|$ of $\ket{1}$.}
\label{tab:val}
\begin{ruledtabular}
\fittab{\begin{tabular}{ccccccc}
$N$ & $\chi$ & $|g_2-g_2^{\rm ED}|$ & $|m_1-m_1^{\rm ED}|$ & adj.$-$dir. & ${\rm var}_1$ & $|\langle T\rangle_1-1|$\\ \hline
16 & 16 & $8.3\times10^{-5}$ & $3\times10^{-6}$ & $3\times10^{-4}$ & $4\times10^{-5}$ & $3\times10^{-7}$ \\
16 & 32 & $3.5\times10^{-7}$ & $9\times10^{-10}$ & $2\times10^{-6}$ & $1\times10^{-8}$ & $8\times10^{-11}$ \\
16 & 48 & $2.2\times10^{-8}$ & $2\times10^{-12}$ & $3\times10^{-9}$ & $4\times10^{-11}$ & $2\times10^{-13}$ \\
16 & 64 & $7.8\times10^{-9}$ & $1\times10^{-13}$ & $4\times10^{-11}$ & $3\times10^{-12}$ & $7\times10^{-15}$ \\
16 & 96 & $7.7\times10^{-9}$ & $2\times10^{-13}$ & $3\times10^{-11}$ & $6\times10^{-12}$ & $1\times10^{-14}$ \\
20 & 16 & $1.2\times10^{-3}$ & $2\times10^{-5}$ & $3\times10^{-4}$ & $2\times10^{-4}$ & $2\times10^{-6}$ \\
20 & 32 & $1.3\times10^{-6}$ & $2\times10^{-8}$ & $7\times10^{-6}$ & $2\times10^{-7}$ & $2\times10^{-9}$ \\
20 & 48 & $6.1\times10^{-9}$ & $1\times10^{-10}$ & $4\times10^{-8}$ & $1\times10^{-9}$ & $7\times10^{-12}$ \\
20 & 64 & $1.4\times10^{-8}$ & $1\times10^{-12}$ & $6\times10^{-9}$ & $2\times10^{-11}$ & $8\times10^{-14}$ \\
20 & 96 & $9.4\times10^{-9}$ & $2\times10^{-13}$ & $4\times10^{-11}$ & $8\times10^{-12}$ & $2\times10^{-14}$ \\
24 & 16 & $4.1\times10^{-3}$ & $4\times10^{-5}$ & $8\times10^{-4}$ & $3\times10^{-4}$ & $5\times10^{-6}$ \\
24 & 32 & $2.1\times10^{-5}$ & $9\times10^{-8}$ & $7\times10^{-5}$ & $1\times10^{-6}$ & $7\times10^{-9}$ \\
24 & 48 & $3.5\times10^{-7}$ & $8\times10^{-10}$ & $3\times10^{-6}$ & $1\times10^{-8}$ & $5\times10^{-11}$ \\
24 & 64 & $1.6\times10^{-7}$ & $2\times10^{-11}$ & $5\times10^{-8}$ & $3\times10^{-10}$ & $1\times10^{-12}$ \\
24 & 96 & $5.1\times10^{-9}$ & $4\times10^{-13}$ & $5\times10^{-11}$ & $1\times10^{-11}$ & $2\times10^{-14}$ \\
\end{tabular}}
\end{ruledtabular}
\end{table}

\section{Boundary conditions, bond dimension, excited state and finite size}
\label{sec:conv-mps}
\emph{Open vs periodic boundaries.} Open chains converge with much smaller bond dimension ($\chi\approx24$ at $N=16$--$24$, against $64$--$96$ on the ring), but they measure a different finite-volume quantity. At the same $h_x$ and $N=24$ the open-chain amplitude is $-1.92$, against $-0.20$ on the ring: the one-particle state is a standing wave and boundary-localized contributions enter $X\ket{0}$. An open-chain zero cannot be matched to the periodic volume $R$ of the field theory without an additional, uncontrolled boundary extrapolation. All production runs therefore use rings.

\emph{Bond dimension and excited state.} Table~\ref{tab:roots} lists every MPS zero with the bond dimensions actually used for $(\ket0,\ket1,\ket x)$ and the $\eta$ shift between the two largest $\chi$. The correction vector and $\ket{1}$ saturate $\chi$ first; the ground state needs $\chi\approx70$--$130$. At $N=70$ the shift of $g_2$ is $10^{-5}$ between $\chi=96$ and 128 and $4\times10^{-7}$ between 128 and 192. At $N=101$, $\chi=128\to192$ moves the zero by $7\times10^{-8}$ in $\eta$; at $\chi=128$ the adjoint$-$direct difference is $2.5\times10^{-6}$ and ${\rm var}_1=1.3\times10^{-8}$ ($1.0\times10^{-6}$ and $8.9\times10^{-10}$ at $\chi=192$). The gap from $\ket1$ to the next zero-momentum level (the $k=\pm2\pi/N$ two-particle pair) is $\approx v^2k^2/2m_1$, about $0.04$ at $N=48$ and $0.02$ at $N=101$; it slows the $\ket1$ sweeps but never caused a misidentification.

\emph{Finite size at fixed $h_z$.} At $h_z=0.05$ the raw lattice zero is $0.2649607$ for $N=47,48,49$ ($R=5.85$--$6.10$) and for $N=80$ ($R=9.95$, $m_1L=32.5$), i.e.\ independent of volume to better than $10^{-6}$ between $R\approx5.8$ and $10$. At $h_z=0.075$, $0.1$ and $0.15$ the bracketing pairs near $R=6$ differ by $\le2\times10^{-7}$. At $R\approx3$ ($m_1L\approx9.5$) the slope is $\approx2\times10^{-3}$ per unit $R$, so the volume dependence there is real. This is expected: the resolvent is evaluated at $E_0+m_1/2$, far below the two-particle threshold, so finite-volume corrections to the \emph{total} amplitude are exponentially small in $m_1L$, even though individual spectral pieces (in particular the lowest level above $A_1$ and the pair levels, Sec.~\ref{sec:mech}) converge slowly; their volume dependence cancels in the sum.

\begin{table}[h]
\caption{All MPS zeros (raw lattice values, Eq.~\eqref{eq:Cconv}; not continuum-extrapolated). Bond-dimension error = shift between the two largest $\chi$; bond dimensions used for $(\ket0,\ket1,\ket x)$ at the largest $\chi$; job hours on a shared 72-core node.}
\label{tab:roots}
\begin{ruledtabular}
\fittab{\begin{tabular}{cccccccc}
$h_z$ & $N$ & $R$ & $\eta$ (raw) & $\chi$ error & $m_1L$ & $\chi$ used & hours\\ \hline
0.05 & 25 & 3.110 & 0.2645144 & $1\times10^{-10}$ & 10.1 & 63, 101, 106 & 0.34 \\
0.035 & 29 & 2.982 & 0.2660432 & $5\times10^{-10}$ & 9.6 & 76, 118, 125 & 0.41 \\
0.035 & 30 & 3.085 & 0.2662082 & $5\times10^{-10}$ & 10.0 & 77, 121, 127 & 0.53 \\
0.025 & 34 & 2.922 & 0.2672269 & $8\times10^{-10}$ & 9.3 & 88, 128, 128 & 0.81 \\
0.025 & 35 & 3.008 & 0.2673894 & $9\times10^{-10}$ & 9.6 & 89, 128, 128 & 0.64 \\
0.0125 & 50 & 2.969 & 0.2692700 & $1\times10^{-8}$ & 9.4 & 124, 128, 128 & 1.69 \\
0.0125 & 51 & 3.029 & 0.2693667 & $2\times10^{-8}$ & 9.6 & 124, 128, 128 & 1.00 \\
0.15 & 26 & 5.811 & 0.2558424 & $8\times10^{-13}$ & 19.9 & 42, 81, 77 & 0.13 \\
0.15 & 27 & 6.034 & 0.2558422 & $3\times10^{-13}$ & 20.7 & 42, 82, 77 & 0.18 \\
0.1 & 33 & 5.941 & 0.2600926 & $6\times10^{-11}$ & 19.9 & 52, 104, 95 & 0.23 \\
0.1 & 34 & 6.121 & 0.2600926 & $6\times10^{-11}$ & 20.6 & 52, 106, 96 & 0.26 \\
0.075 & 38 & 5.868 & 0.2624105 & $5\times10^{-10}$ & 19.5 & 57, 119, 111 & 0.51 \\
0.075 & 39 & 6.022 & 0.2624104 & $6\times10^{-10}$ & 20.0 & 57, 120, 111 & 0.43 \\
0.05 & 47 & 5.846 & 0.2649607 & $4\times10^{-9}$ & 19.1 & 70, 128, 128 & 1.29 \\
0.05 & 48 & 5.971 & 0.2649607 & $4\times10^{-9}$ & 19.5 & 70, 128, 128 & 1.09 \\
0.05 & 49 & 6.095 & 0.2649607 & $4\times10^{-9}$ & 19.9 & 70, 128, 128 & 1.44 \\
0.05 & 80 & 9.951 & 0.2649607 & $7\times10^{-9}$ & 32.5 & 66, 128, 128 & 2.13 \\
0.035 & 58 & 5.965 & 0.2666833 & $2\times10^{-8}$ & 19.3 & 83, 128, 128 & 1.21 \\
0.025 & 70 & 6.016 & 0.2679732 & $1\times10^{-7}$ & 19.3 & 97, 128, 128 & 1.57 \\
0.0125 & 101 & 5.998 & 0.2698969 & $7\times10^{-8}$ & 19.0 & 127, 192, 192 & 2.90 \\
\end{tabular}}
\end{ruledtabular}
\end{table}

\emph{Resources.} Memory is $\le1.1$\,GB per job at $N=101$, $\chi=192$. The full $R=6$ set (12 zeros) took about 11 job-hours and the $R=3$ set 5.4 job-hours, run concurrently on one shared 72-core node. One further halving of $h_z$ ($0.00625$, $N\approx146$, $\chi\approx192$--$256$) would cost about 1--2 days per zero; it was not attempted.
\section{Matched-volume continuum extrapolations}
\label{sec:cont}
\emph{Interpolation to fixed volume.} For each $h_z$ the raw lattice zeros $\eta(h_z,N)$ are interpolated to the target $R$ using only zeros within $|R-R_{\rm target}|<1$, so that the $R\approx3$ and $R\approx6$ data are never mixed. With three nearby $N$ the interpolation is quadratic (the difference from linear is kept as an error); with two it is linear; a single $N$ within $|\Delta R|<0.15$ is accepted with an error of $3|\Delta R|$ times the largest slope $|\partial\eta/\partial R|$ observed between bracketing $N$ near the target ($1.0\times10^{-6}$ per unit $R$ at $R=6$). ED zeros ($N\le24$) and MPS zeros enter on equal footing; where both exist they agree to $\lesssim10^{-8}$. Table~\ref{tab:contpts} lists the resulting fixed-volume points.

\begin{table}[h]
\caption{Lattice zeros interpolated to fixed volume $R=3$ and $R=6$, with the sites $N$ used and their source.}
\label{tab:contpts}
\begin{ruledtabular}
\fittab{\begin{tabular}{cccccc}
$h_z$ & $h_z^{8/15}$ & $\eta(R=3)$ & $N$ (source) & $\eta(R=6)$ & $N$ (source)\\ \hline
0.0125 & 0.0966 & 0.2693200 & 51,50 (MPS) & 0.2698969 & 101 (MPS) \\
0.025 & 0.1398 & 0.2673739 & 35,34 (MPS) & 0.2679732 & 70 (MPS) \\
0.035 & 0.1673 & 0.2660714 & 29,30 (MPS) & 0.2666833 & 58 (MPS) \\
0.05 & 0.2024 & 0.2643439 & 24,25,23 (ED+MPS) & 0.2649607 & 48,49,47 (MPS) \\
0.075 & 0.2512 & 0.2617945 & 19,20,18 (ED) & 0.2624104 & 39,38 (MPS) \\
0.1 & 0.2929 & 0.2594773 & 17,16,18 (ED) & 0.2600926 & 33,34 (MPS) \\
0.15 & 0.3636 & 0.2552870 & 13,14,12 (ED) & 0.2558422 & 27,26,24 (ED+MPS) \\
0.2 & 0.4239 & 0.2513667 & 12,11,13 (ED) & 0.2518859 & 23,24,22 (ED) \\
\end{tabular}}
\end{ruledtabular}
\end{table}

\emph{Fit families.} At fixed $R$, lattice corrections to the zero are expanded in powers of $h_z^{8/15}\propto am_1$:
\begin{equation}
\eta(R;h_z)=\etas(R)+\sum_k c_k\,h_z^{p_k},
\end{equation}
with the families C: $p=\{8/15,16/15\}$; E: $\{8/15,16/15,24/15\}$; G: $\{8/15,16/15,2\}$; H: $\{8/15,16/15,22/15\}$; J: $\{8/15,16/15,22/15,24/15\}$. The powers $8/15$ and $16/15$ are the first and second order in $am_1$ (equivalently in $h_x-1\propto h_z^{8/15}$ at fixed $\eta$); $2$ is the leading analytic correction in $h_z$; $22/15$ and $24/15$ represent products of these. Single-correction forms and forms that omit the $16/15$ term fail by orders of magnitude in $\chi^2$ and are not used. All fits are weighted least squares with per-point errors $\sigma_i=\max(\sigma_{\rm floor},\,\chi\text{-error},\,\tfrac14|\text{lin}-\text{quad}|)$.

\begin{figure}[h]
\includegraphics[width=\linewidth]{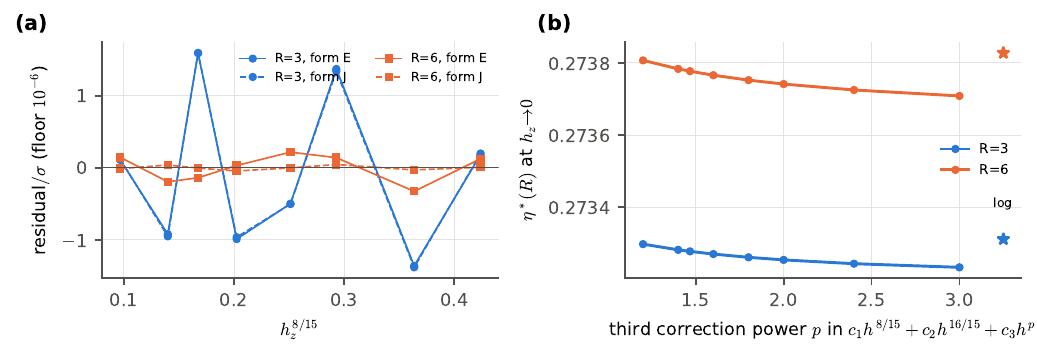}
\caption{(a) Normalized residuals of the fit families E and J at $R=3$ and $R=6$ (floor $10^{-6}$). (b) Intercept vs the third correction power $p$; stars: logarithmic correction.}
\label{fig:fits}
\end{figure}

\emph{Error floors and residuals.} The bond-dimension errors at the larger $h_z$ are $10^{-10}$--$10^{-13}$, far below any plausible size of the omitted higher-order terms. With such small errors a reduced $\chi^2$ much larger than one measures the incompleteness of the fit model, not a failure of the data, and it would make otherwise adequate forms look excluded. We therefore repeat all fits with floors $\sigma_{\rm floor}=10^{-7}$, $10^{-6}$, $3\times10^{-6}$ and $10^{-5}$ (Table~\ref{tab:floors}). With a floor of $10^{-6}$ every three-correction form at $R=6$ has $\chi^2/{\rm dof}\le0.4$ and the intercepts lie in $[0.27374,0.27378]$, independently of the floor. The two-correction form C remains excluded ($\chi^2/{\rm dof}=165$ at $10^{-6}$). At $R=3$ the residuals alternate in sign at the $1$--$1.5\sigma$ level [Fig.~\ref{fig:fits}(a)], a pattern characteristic of interpolation noise between the discrete $N$ (two-point linear interpolation at $m_1L\approx9.5$, where $\eta$ still depends on $R$) rather than of a missing power; the intercepts of E, G, H lie in $[0.27325,0.27330]$ for floors $\ge10^{-6}$, while J gives $0.27313$ at the largest floor.

\begin{table*}[t]
\caption{Intercept $\etas(R)$ and $\chi^2/{\rm dof}$ (in parentheses) of the fit families at different error floors, all eight $h_z$.}
\label{tab:floors}
\resizebox{\textwidth}{!}{\begin{tabular}{ccccccccccc}\hline\hline
& \multicolumn{5}{c}{$R=3$} & \multicolumn{5}{c}{$R=6$}\\
floor & C & E & G & H & J & C & E & G & H & J\\ \hline
$10^{-7}$ & 0.27321\,(33.1) & 0.27324\,(16.8) & 0.27323\,(15.1) & 0.27324\,(17.4) & 0.27315\,(8.7) & 0.27362\,(16320.7) & 0.27377\,(6.4) & 0.27374\,(36.6) & 0.27378\,(30.0) & 0.27376\,(0.2) \\
$10^{-6}$ & 0.27319\,(16.9) & 0.27327\,(2.1) & 0.27325\,(2.2) & 0.27328\,(2.1) & 0.27327\,(2.8) & 0.27362\,(165.5) & 0.27377\,(0.1) & 0.27374\,(0.4) & 0.27378\,(0.3) & 0.27376\,(0.0) \\
$3\times10^{-6}$ & 0.27317\,(6.7) & 0.27326\,(1.1) & 0.27325\,(1.1) & 0.27327\,(1.1) & 0.27326\,(1.4) & 0.27362\,(18.4) & 0.27377\,(0.0) & 0.27374\,(0.0) & 0.27378\,(0.0) & 0.27376\,(0.0) \\
$10^{-5}$ & 0.27314\,(2.2) & 0.27329\,(0.5) & 0.27327\,(0.4) & 0.27330\,(0.5) & 0.27313\,(0.5) & 0.27362\,(1.7) & 0.27377\,(0.0) & 0.27374\,(0.0) & 0.27378\,(0.0) & 0.27376\,(0.0) \\
\hline\hline\end{tabular}}
\end{table*}

\emph{Sensitivity to omitted correction powers.} To test whether the result depends on the assumed exponents, Table~\ref{tab:omit} varies the third power continuously ($p=1.2$--$3$), lets it float, replaces it by a logarithm $h_z^{16/15}\ln h_z$, and fits a two-term form with a free second power. At $R=6$ all variants with $\chi^2/{\rm dof}<3$ lie in $[0.27373,0.27383]$; the logarithmic variant gives the largest value ($0.27383$, $\chi^2/{\rm dof}=2.2$). A large third power ($p=3$) gives $0.27371$ but is disfavoured ($\chi^2/{\rm dof}=6.4$). The free exponent comes out $p=1.71\pm0.22$, compatible with $22/15$, $24/15$ or $2$. Leave-one-out ranges of the forms E, G, H, J at $R=6$ are all within $[0.27373,0.27379]$. Fig.~\ref{fig:fits}(b) shows the dependence on $p$.

\begin{table}[h]
\caption{Intercepts for alternative correction terms (floor $10^{-6}$), with $\chi^2/{\rm dof}$.}
\label{tab:omit}
\begin{ruledtabular}
\fittab{\begin{tabular}{lcccc}
corrections & $\etas(3)$ & $\chi^2$/dof & $\etas(6)$ & $\chi^2$/dof\\ \hline
$h^{8/15},h^{16/15},h^{1.20}$ & 0.27330 & 8.6/4 & 0.27381 & 5.6/4 \\
$h^{8/15},h^{16/15},h^{1.40}$ & 0.27328 & 8.4/4 & 0.27378 & 2.0/4 \\
$h^{8/15},h^{16/15},h^{1.47}$ & 0.27328 & 8.4/4 & 0.27378 & 1.3/4 \\
$h^{8/15},h^{16/15},h^{1.60}$ & 0.27327 & 8.4/4 & 0.27377 & 0.3/4 \\
$h^{8/15},h^{16/15},h^{1.80}$ & 0.27326 & 8.5/4 & 0.27375 & 0.1/4 \\
$h^{8/15},h^{16/15},h^{2.00}$ & 0.27325 & 8.8/4 & 0.27374 & 1.6/4 \\
$h^{8/15},h^{16/15},h^{2.40}$ & 0.27324 & 9.7/4 & 0.27373 & 8.3/4 \\
$h^{8/15},h^{16/15},h^{3.00}$ & 0.27323 & 11.6/4 & 0.27371 & 25.5/4 \\
$h^{8/15},h^{16/15},h^{16/15}\ln h$ & 0.27331 & 8.9/4 & 0.27383 & 9.0/4 \\
$h^{8/15},h^{16/15},h^{p}$ ($p$ free) & 0.27327 & 8.4/3 [$p=1.56$] & 0.27376 & 0.0/3 [$p=1.71\pm0.22$] \\
$h^{8/15},h^{p}$ ($p$ free) & 0.27330 & 8.7/4 [$p=1.18$] & 0.27381 & 5.9/4 [$p=1.19\pm0.00$] \\
\end{tabular}}
\end{ruledtabular}
\end{table}

\emph{Adopted lattice continuum values}:
\begin{itemize}
\item $\etas(R=6)=0.27376$; spread of the adequate families and floors $\pm3\times10^{-5}$ ($[0.27374,0.27378]$); range including omitted-power variants with $\chi^2/{\rm dof}<3$ $[0.27373,0.27383]$ ($0.27371$ for the disfavoured $p=3$). We quote a conservative $\pm1\times10^{-4}$, which covers all tested variants. It is not a rigorous bound: a correction with an exponent below $8/15$, or a stronger logarithm than tested, could move the intercept further. Such terms are not expected from the operator content of the lattice model, but we have not excluded them.
\item $\etas(R=3)=0.27327$, range $[0.27313,0.27331]$ over families, floors and omitted-power variants.
\item The point $h_z=0.0125$ ($N=101$) was added last. Dropping it changes the intercepts of E, G, H, J at $R=6$ by $\le1\times10^{-5}$, so the extrapolation from $h_z\ge0.025$ predicted it.
\end{itemize}

\begin{figure*}[t]
\includegraphics[width=\textwidth]{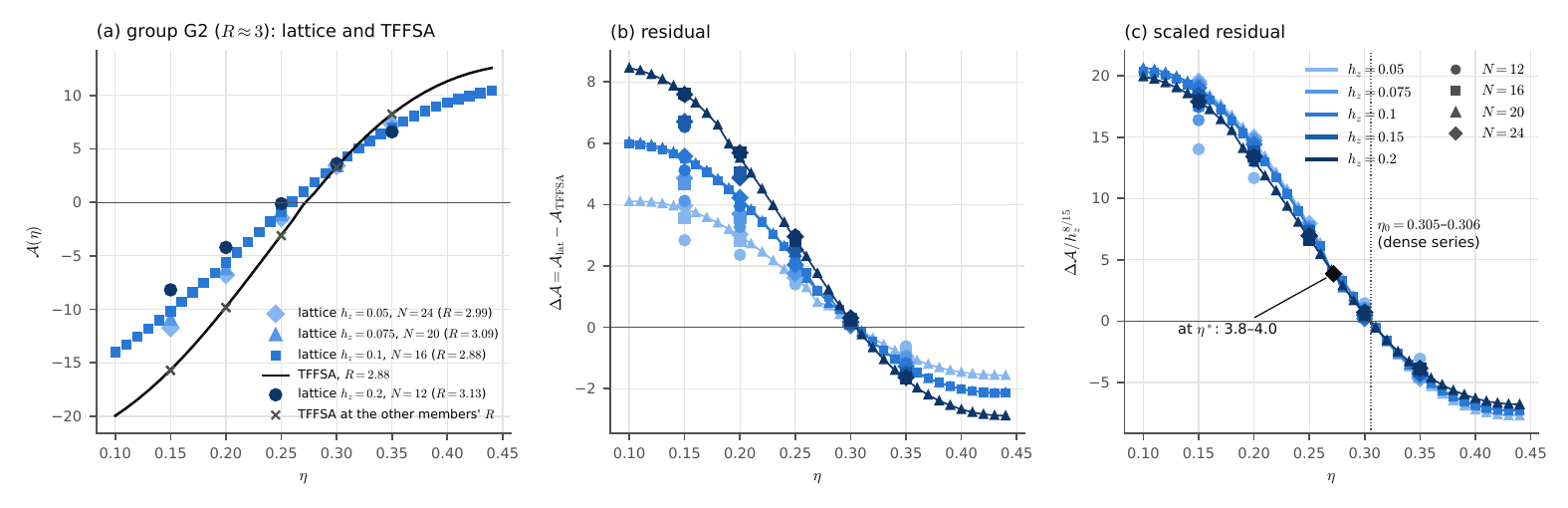}
\caption{Lattice data collapse. (a) Matched-$R$ group G2 ($R=2.88$--$3.13$): lattice $\mathcal{A}(\eta)$ and the TFFSA (cutoff-extrapolated; raw $\ell=20$ where no adequate fit) at $R=2.88$ (line) and at the other members' $R$ (crosses). (b) Residual $\Delta \mathcal{A}=A_{\rm lat}-A_{\rm TFFSA}$ at each system's own $R$, all $(h_z,N)$. (c) $\Delta \mathcal{A}/h_z^{8/15}$. The scaled residual vanishes at $\eta_0=0.305$--$0.306$ (dense series; all series 0.302--0.316) and equals 3.8--4.0 at the TFFSA zero $\eta^*(R)$, i.e.\ $\delta\eta^*_{\rm lat}\simeq-\Delta \mathcal{A}(\eta^*)/\partial_\eta \mathcal{A}\approx-0.031\,h_z^{8/15}$. The $N=12$ outliers at $\eta=0.15,\,0.2$ have $R\approx1.5$--$1.9$ (finite size).}
\label{fig:collapse}
\end{figure*}

\emph{Data collapse of the amplitude.} The amplitude itself, not only its zero, approaches the continuum with the leading correction $\propto h_z^{8/15}$. Figure~\ref{fig:collapse} compares the existing lattice amplitudes (220 points, five $h_z$ and $N=12$--$24$; no new lattice runs) with the TFFSA amplitude at each system's own $R$, converted with $G_{\rm lat}=-(N/\pi)G$ (Sec.~\ref{sec:lat}). In every group of systems at nearly equal $R$, rescaling the residual $\Delta \mathcal{A}=A_{\rm lat}-A_{\rm TFFSA}$ by $h_z^{-8/15}$ reduces its relative spread by a factor $2.7$--$7.7$ at every $\eta$. The scaled residual vanishes at $\eta_0=0.305$--$0.306$ (series with dense $\eta$ sampling) and equals $3.8$--$4.0$ at the TFFSA zero, so the lattice zero at finite $h_z$ is displaced by $\delta\eta^*_{\rm lat}\simeq-\Delta \mathcal{A}(\eta^*)/\partial_\eta \mathcal{A}\approx-0.031\,h_z^{8/15}$.

\emph{Infinite volume.} The raw lattice zero is independent of $R$ to better than $10^{-6}$ from $R\approx5.8$ to $9.95$ at $h_z=0.05$, and to $\le2\times10^{-7}$ across $R\approx6$ at $h_z=0.075$--$0.15$ (Sec.~\ref{sec:conv-mps}). Assuming that this plateau, observed at every lattice spacing where it was tested, persists in the continuum limit, $\etas_\infty=\etas(R=6)$ within $\sim10^{-6}$, and
\begin{equation}
\etas_\infty=0.2738\pm0.0001\quad(\text{lattice continuum, MPS+ED}).
\end{equation}
The two inputs to this statement are the observed volume plateau and the tested family of continuum-correction terms. A continuum extrapolation directly at $R=10$ (requiring $N\approx170$ at $h_z=0.0125$) was not performed.
\section{TFFSA cross-check of the dark point}
\label{sec:xcheck}
\emph{Pre-registration and blinding.} The TFFSA calculation (Sec.~\ref{sec:tffsa}) was carried out under a written
analysis plan, fixed before any TFFSA value of $\etas$ existed: volumes and cutoff ladders, root brackets from a fixed
TFFSA-only scan of $0.20\le\eta\le0.34$, extrapolation families, minimum cutoffs, error floor, adequacy criterion, band
definition, and the decision rules of the comparison. The analyst knew the lattice and earlier TCSA values, so the
blinding was procedural: no lattice or TCSA value of $\etas$ was an input, bracket, prior, fit constraint or stopping
criterion; the comparison script was written only after the TFFSA results had been frozen (checksummed); and the
$R=3$ result was reported without any comparison value. Seven amendments were appended to the plan, each dated and
committed; two (Amendments 3 and 6) were written after the corresponding results had been seen and are labelled post
hoc. Neither changed an $\etas$ input, ladder, family, floor or band rule. Amendment 7, which extended the $R=6$ ladder
(below), was committed before the first new evaluation but after the comparison had been unblinded.

\emph{Stages.} Stage 4 established the $R=3$ cutoff study ($\ell=9$--24). Stage 5 tested the renormalized drive, which
failed its pre-registered convergence criterion (free exponent $0.74$ instead of $>1.5$); production therefore uses the
unrenormalized drive. Stage 6 computed the production ladders $\ell=8$--24 at $R=2$, 4, 5, 6, 8 and 10 (102 roots, no
adjoint flags), with the Stage 4 ladder as the $R=3$ production. Stage 7 ran the comparison once on the frozen files. Stage 8 extended the $R=6$ ladder to $\ell=28$.

\emph{Production bands.} Families F1, F4, F5, Fx (Sec.~\ref{sec:tffsa}); $p_{\rm Fx}$ is the free exponent.
\begin{center}
\begin{tabular}{lccl}
$R$ & band & $p_{\rm Fx}$ & raw $\etas(\ell)$\\ \hline
2 & $[0.266096,0.266127]$ & 0.97 & monotone increasing\\
3 & $[0.273220,0.273294]$ & 0.94 & monotone increasing\\
4 & $[0.273652,0.273804]$ & 0.88 & monotone increasing\\
5 & $[0.273623,0.273924]$ & 0.79 & minimum at $\ell=11$\\
6 ($\ell\le28$) & $[0.273608,0.274132]$ & $0.52\pm0.04$ & minimum at $\ell=23$, rising for $\ell=24$--28\\
8, 10 & \multicolumn{3}{l}{excluded by the pre-registered convergence criterion (pre-asymptotic)}\\
\end{tabular}
\end{center}
At $R=6$ ($\ell_{\max}=28$) the families give F1 $0.273720$--$0.273755$, F5 $0.273702$--$0.273737$, F4
$0.273608$--$0.273633$ and Fx $0.27397$--$0.27413$ ($p\approx0.49$--$0.58$). The spread F4--Fx is the systematic.

\begin{figure}[t]
\includegraphics[width=\linewidth]{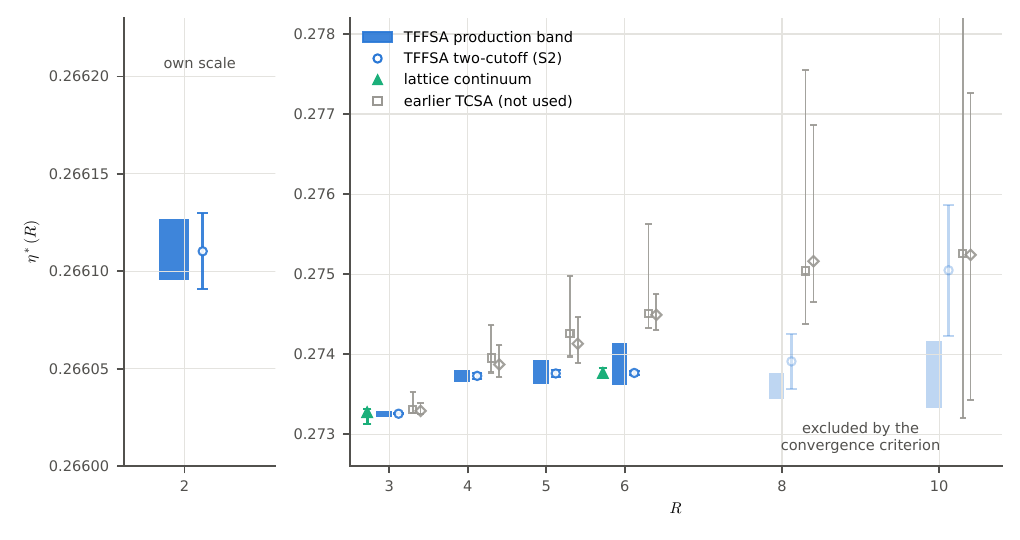}
\caption{$\etas(R)$: TFFSA production bands (filled; $R=6$ from Stage 8, $\ell\le28$; $R=8$, 10 faded, excluded by the
convergence criterion), the two-cutoff series S2 (open circles; $R=6$ extended to $\ell=24$) and the lattice continuum
values. Grey open markers: the earlier TCSA routes, shown for reference and not used. $R=2$ on its own scale.}
\label{fig:tffsaR}
\end{figure}

\begin{figure}[t]
\includegraphics[width=0.8\linewidth]{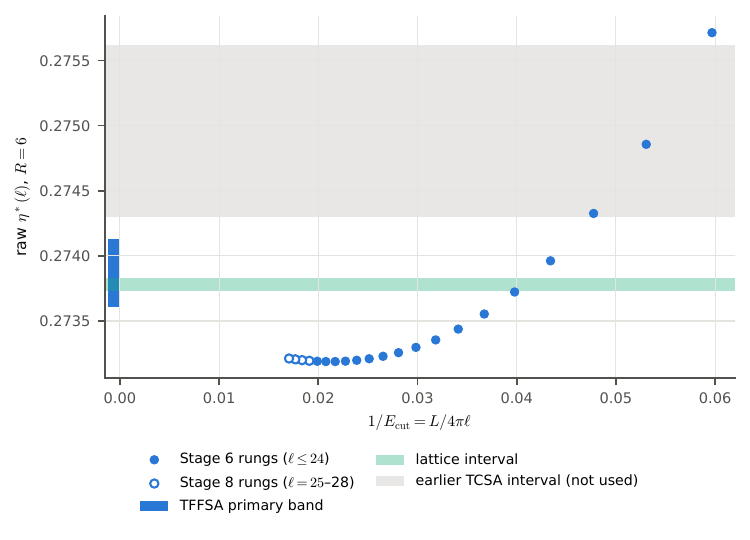}
\caption{Raw TFFSA zero at $R=6$ against $1/E_{\rm cut}$: Stage 6 rungs ($\ell\le24$, filled) and Stage 8 rungs
($\ell=25$--28, open), the primary band (at $1/E_{\rm cut}=0$) and the lattice interval. Light grey: the earlier TCSA
interval, shown for reference and not used.}
\label{fig:tffsafan}
\end{figure}

\emph{Interval rule and verdict.} TFFSA and a method agree at a given $R$ if the TFFSA band, widened on each side to at
least $2\times10^{-5}$ from its midpoint, overlaps that method's interval, and disagree if the two are disjoint. The
intervals were fixed in the plan: lattice $[0.27313,0.27331]$ ($R=3$) and $[0.27373,0.27383]$ ($R=6$); TCSA
$[0.27430,0.27562]$ ($R=6$). The pre-registered outcome at $R=6$ is \textbf{``(A) Settled: lattice''}: the band
$[0.273608,0.274132]$ contains the lattice interval (margin $1.0\times10^{-4}$) and is disjoint from the TCSA interval by
$1.68\times10^{-4}$, i.e.\ $1.48\times10^{-4}$ beyond the $2\times10^{-5}$ requirement. With the ladder up to $\ell=24$
(Stage 7) the outcome had been ``Lattice confirmed --- marginal'', with a deciding margin of $1.2\times10^{-6}$. At $R=3$
the band overlaps both the lattice and the TCSA values. Figures~\ref{fig:tffsaR} and \ref{fig:tffsafan} show the bands
and the $R=6$ ladder.

\emph{Supplementary series} (pre-registered, not part of the decision rules).
\begin{itemize}
\item S2, two-cutoff amplitude: at $R=6$, extended to $\ell=24$, $[0.273738,0.273790]$, $p=0.999\pm0.036$, all 12 fits
adequate; at $R=4$ $[0.273692,0.273762]$ and $R=5$ $[0.273710,0.273805]$, flat in $R$. Every S2 midpoint lies inside the
production band.
\item S1, energy truncation: $R=3$ gives $0.273285$, converging from the other side; at $R=6$ no fit is adequate.
\item S3, first-order tail correction: useful at $R\le3$; it breaks down for $R\ge4$.
\item $R=6$ checks of the extended ladder: $\ell_{\min}\in\{19,22\}$ gives $[0.27365,0.27402]$; Fx with $p$ restricted
to $[0.7,1.3]$ gives $0.27380$--$0.27384$, but $p$ sits at the bound, so this is not informative; the rising
differences grow from $2.2\times10^{-6}$ to $6.6\times10^{-6}$ per rung over $\ell=24$--28, whereas a pure $E_{\rm cut}^{-1}$
regime would give about $1.5$--$2\times10^{-5}$ per rung. The crossover is still in progress, so the $R=6$ extrapolation
remains model dependent; even the adequate fit closest to the TCSA interval stays below it.
\end{itemize}

\emph{Limitations.} Level truncation degrades at large $mL$: soft multi-particle states cost about $m$ each but do not
count toward the level. TFFSA therefore does not independently reach $R\ge8$. The infinite-volume value rests on the
lattice volume plateau (Sec.~\ref{sec:conv-mps}), now corroborated by the flatness of TFFSA between $R=4$ and 6.

\emph{Free-energy cross-check.} The static limit of the second-order response is fixed by the free energy
(Sec.~\ref{sec:scaling}). Its zero $\eta_s$ was obtained in two independent ways: from the free-energy function of
Ref.~\cite{FonsecaZamolodchikov2003} (route L), $\eta_s=0.2003558$; and from the TFFSA vacuum energy, cutoff extrapolated
(route T), $[0.2003476,0.2003548]$ at $R=6$. We quote $\eta_s=0.20035(1)$.

\emph{Earlier TCSA calculation.} An earlier truncated-conformal-space (TCSA) calculation of the same finite-volume
zero agreed with the lattice at $R=3$ ($0.27331$ and $0.27329$ for two cutoff extrapolations, against $0.27327$) but rose
with volume for $R\ge5$, to $0.27451$ at $R=6$, where its cutoff correction is $+9.3\times10^{-3}$. TFFSA is flat in $R$
between $R=4$ and 6 and departs from TCSA in that range. This identifies the TCSA disagreement as a growing bias of its
ultraviolet extrapolation at large $R$, consistent with the $\Lambda^{-1}$ term ($\sigma\times\varepsilon\to\sigma$) of the
TCSA spectrum, which is absent in TFFSA, where the thermal perturbation is exact. The TCSA results are not used anywhere
in this work.

\section{Decomposition $\mathcal A=D+T$}\label{sec:mech}

\paragraph{Exact identity.} In finite volume,
$G=\sum_n X_{1n}X_{n0}/(E_n-E_0-\Omega)$ with $X_{mn}=\langle m|M|n\rangle$. At $\Omega=m_1/2$ the $n=0,1$ terms combine
into $X_{10}(X_{11}-X_{00})/\Omega$. In the complete Hilbert space, $X_{11}-X_{00}=\partial_\tau m_1$
(Hellmann--Feynman), and $\sqrt{m_1/L}\,X_{10}=F_1$ up to exponentially small corrections~\cite{PozsgayTakacs2008a,PozsgayTakacs2008b}. This gives Eq.~(4) of the main text.

\paragraph{Truncated Hellmann--Feynman.} In the TFFSA basis, the states depend on $\tau$. So at finite cutoff the matrix
element $X_{11}-X_{00}$ of the truncated drive differs from the derivative of the truncated gap. The difference is the
out-of-space term of the exact identity of Sec.~\ref{sec:tffsa}. We therefore define $D$ with the finite-difference
derivative of the spectrum,
\begin{equation}
  D=\frac{F_1\,\partial_\tau m_1^{\rm(FD)}}{\Omega},\qquad T=\mathcal A-D,
\end{equation}
so that $D$ vanishes exactly at the $\eta_{\min}$ of each truncation, and the truncation error is carried by $T$.
Three checks support this:
\begin{itemize}
  \item In the free theory the two definitions agree to $6\times10^{-13}$.
  \item At small $h$ their relative difference is $\propto h^2$.
  \item At $R=4$ and $\eta^*$, the alternative $D_{\rm ME}$, built from matrix elements, differs from $D$ by $0.18$ at
    $\ell=24$. The difference extrapolates to $[-2.2,+0.3]\times10^{-3}$, consistent with zero; the same holds at every
    $\eta$ for $R=3$--$5$.
\end{itemize}
At $R=6$ the difference falls as $\ell^{-1}$ through $\ell=28$ ($\ell\,(D_{\rm ME}-D)=6.25$--$6.35$), but no
extrapolation family is adequate. In a conformal basis that does not depend on $\tau$, the two definitions coincide at
every cutoff.

\paragraph{Results.}
\begin{itemize}
  \item $\eta_{\min}=0.2969361(2)$, $0.2980000(12)$, $0.298079(7)$ and $0.29808(3)$ for $R=3$--$6$.
  \item At $R=4$: $T(0.25)=3.375(4)$, $T(0.30)=2.998(4)$ and $dT/d\eta=-7.566(4)$. The slope of $D$ is $126.02$ at
    $\eta_{\min}$ and $135.89$ on average over $[0.25,0.30]$, the increase coming from the variation of $F_1$ and
    $\Omega$ and from the cubic term of $m_1(\eta)$.
  \item Their sum reproduces $\partial_\eta\mathcal A$ of Sec.~\ref{sec:robust}.
  \item $T(\eta^*)$ rises by 3\% from $R=3$ to $R=4$. This is the finite size of $A_2$ (below). At $R\ge5$ the cutoff
    ladder ($\ell\le24$, and $\ell\le28$ at $R=6$) does not converge well enough to give an adequate extrapolation of
    $T$ separately, although $\mathcal A$ and $\eta^*$ remain well determined.
\end{itemize}

\paragraph{Controlled expansion.} Let $\eta_k$ be the zero of $D+T$ with both expanded in $\eta-\eta_{\min}$ to order
$k$; $k=1$ means linear $D$ and constant $T$, i.e.\ Eq.~(5) of the main text. At fixed cutoff $\ell=24$, with no
extrapolation, $\eta_k-\eta^*$ is
\begin{center}
\begin{tabular}{ccccc}
$R$ & $k=1$ & $k=2$ & $k=3$ & full\\ \hline
3 & $+3.0\times10^{-4}$ & $+1.25\times10^{-4}$ & $+5.6\times10^{-6}$ & $2\times10^{-8}$\\
4 & $+3.3\times10^{-4}$ & $+1.23\times10^{-4}$ & $+4.1\times10^{-6}$ & $3\times10^{-8}$\\
5 & $+3.0\times10^{-4}$ & $+1.16\times10^{-4}$ & $+3.6\times10^{-6}$ & $3\times10^{-8}$\\
6 & $+2.65\times10^{-4}$ & $+1.08\times10^{-4}$ & $+3.2\times10^{-6}$ & $3\times10^{-8}$\\
\end{tabular}
\end{center}
The cutoff-extrapolated curves give the same pattern at $R=3,4$, within the $\pm7\times10^{-5}$ uncertainty of
$\eta^*$. Adding the slope of $T$ alone, without the matching curvature of $D$, overshoots.
The expansion must be taken at consistent order.

\paragraph{What carries $T$.} $A_2$ is stable at $\eta^*$ but shallow.
\begin{itemize}
  \item Ref.~\cite{Zamolodchikov2013} places its unbinding at $\eta_{\rm FZ}=-2.08(2)$, i.e.\ $\eta_2=0.331(3)$ here.
  \item Our TFFSA binding energies $B=2m_1-m_2$ at $\eta=0.15$--$0.20$ ($\mu L\ge5.7$), fitted to
    $B=b(\eta_2-\eta)^2+c(\eta_2-\eta)^3$, give $\eta_2=0.356$ and $0.331$ at $R=6$ and $8$; at $R=10$ the cutoff extrapolation is not adequate, and the raw values continue the downward trend.
    These values decrease with volume, consistently with Ref.~\cite{Zamolodchikov2013}; the extrapolation from
    $\eta\le0.2$ limits their precision to about $\pm0.01$.
  \item These fits and five-point fits over $\eta=0.10$--$0.20$ give $B(\eta^*)=0.046$--$0.071$, i.e.\ 1.5--2.3\% of $m_1$. The corresponding size is
    $1/\mu\approx2.5\,|h|^{-8/15}$, comparable to the box for $R\le6$.
\end{itemize}
In finite volume the lowest level above $A_1$ ($e_2/m_1=1.961$ at $R=4$ and $1.975$ at $R=6$) therefore approaches the
threshold like a delocalized state rather than exponentially. Its spectral term grows roughly as $\sqrt L$ and
alone exceeds $T$:
\begin{center}
\begin{tabular}{cccc}
contribution to $T$ (at $\eta^*$) & $R=4$ & $R=5$ & $R=6$\\ \hline
lowest level above $A_1$ & $121\%$ & $136\%$ & $151\%$\\
all levels above $2m_1$  & $-28\%$ & $-45\%$ & $-61\%$\\
\end{tabular}
\end{center}
Only the sum $T$ is meaningful. We do not split it into bound-state and continuum parts in infinite volume.
\section{Scaling of the nonlinear response and its zeros}
\label{sec:scaling}

\paragraph{Scaling form.} The coupling to $\int\!O$ has mass dimension $2-\Delta_O$, so $\chi^{(n)}$ has dimension
$\Delta_B-n(2-\Delta_O)$. For $B=O=\varepsilon$ this gives $\chi^{(n)}=|h|^{\frac{8}{15}(1-n)}\Phi^{(n)}$. Because
$\Delta_\varepsilon=1$, $\int\!\varepsilon$ is dimensionless, and every matrix element of the drive between
finite-volume eigenstates is a function of $\eta$ and $m_1L$ only, which makes Eq.~(6) of the main text exact up to
lattice corrections. At $h=0$ the static response reduces to $\partial_\tau^{n+1}(\tau^2\log\tau^2)\propto\tau^{1-n}$,
consistent with Eq.~(6). A $\sigma$ admixture enters with a coefficient of dimension $7/8$, i.e.\ in
units of $|h|^{7/15}$, as used in Sec.~\ref{sec:robust}. The leading lattice corrections are relative
$O(h_z^{8/15})$, from nonlinear scaling fields and from the $\sigma$ component of $\sigma^x_j$ allowed at $h_z\ne0$.

\paragraph{Static zeros.} The static response is $\chi^{(n)}\propto\partial_\tau^{n+1}f$, with
$f=|h|^{16/15}\tilde\Phi(\eta)$ in the normalization of Ref.~\cite{FonsecaZamolodchikov2003}, where the free-fermion
logarithm is contained in $\tilde\Phi$. We evaluate $\tilde\Phi^{(n+1)}$ in two independent ways:
\begin{itemize}
  \item from the dispersion relation of Ref.~\cite{FonsecaZamolodchikov2003}, which reproduces their Table~4 to
    $6\times10^{-8}$;
  \item from TFFSA finite differences of the vacuum energy, adding the bulk term $2\pi/\eta$.
\end{itemize}
For $n=2$ the two routes agree, $\eta_s=0.2003558$ and $[0.2003476,0.2003548]$ ($R=6$). The real zeros of
$\tilde\Phi^{(n+1)}$ are
\begin{center}
\begin{tabular}{cccc}
$n$ & zeros & signs at $\eta\to-\infty/+\infty$ & sign changes\\ \hline
1 & none & $+/+$ & 0\\
2 & $0.2004$ & $-/+$ & 1\\
3 & $0.0146,\ 0.384$ & $-/-$ & 2\\
4 & $-0.125,\ 0.229,\ 0.498$ & $-/+$ & 3\\
\end{tabular}
\end{center}
All of them are sign changes; none is tangent. The end signs follow the duality ratio $(-1)^{n+1}$, and the counts
saturate the Rolle bound $n-1$, with interlacing zeros.

\paragraph{Sign index.} For a real, continuous response that is nonzero beyond some $|\eta|>\eta_0$, opposite end
signs fix the parity of the number of sign-changing zeros (zeros of odd multiplicity). Tangent zeros are not excluded.
The free-Majorana dynamic responses have a definite sign over the relevant frequency ranges for $n=2,3,4$
($\chi^{(2)}>0$, $\chi^{(3)}<0$, $\chi^{(4)}>0$), so the index also holds for the corresponding harmonics at those
orders.

\paragraph{Second harmonic.} With $\bar M=M-\langle0|M|0\rangle$ and $n,k\ge1$,
\begin{equation}
  \chi_{\rm SHG}(\omega)=\frac1L\sum_{n,k}\bar X_{0n}\bar X_{nk}\bar X_{k0}\Big[\frac{1}{(E_n-2\omega)(E_k-\omega)}
  +\frac{1}{(E_n+\omega)(E_k-\omega)}+\frac{1}{(E_n+2\omega)(E_k+\omega)}\Big].
\end{equation}
The $n=1$ term of the first bracket is $X_{01}G(\omega)/[L(m_1-2\omega)]$. Its residue at $2\omega=m_1$ is $\propto
F_1\mathcal A$; numerically it matches $X_{01}G/L$ to $3\times10^{-12}$ and vanishes at $\eta^*$.
\begin{itemize}
  \item \emph{Topology.} The zero line $\eta_\chi(\omega)$ has exactly one crossing at every $\omega$, cutoff and
    volume ($R=3,4,6$). The search for local minima of $|\chi|$ finds no tangent zero or near-miss.
  \item \emph{The $2\omega\to m_1$ end.} The line meets $\eta^*$ within bands at $R=3$, $4$ and $6$. Its slope matches
    the pole prediction $-m_1B/{\rm Res}'$ to $1\%$, with equality on a fine $\omega$ grid.
  \item \emph{The $\omega\to0$ end.} In the continuum it is the static zero by definition. At finite cutoff the sum
    over states for $\chi(0)$ converges slowly, because the truncated basis depends on $\tau$. After the static
    offset is subtracted, the line ends at $0.200345$ ($R=4$), consistent with $\eta_s$.
\end{itemize}

\paragraph{Third harmonic.} The third-harmonic response has a three-photon pole at $3\omega=m_1$ with residue
$\propto F_1\mathcal A_3$ (verified to $3\times10^{-11}$). Its two zero lines start at the static zeros (after the
static offset is subtracted: $0.0147$, $0.3842$) and keep two crossings at every $\omega$. As $3\omega\to m_1$ they end
on the two zeros of $\mathcal A_3$ at the same truncation. At $R=3$, per cutoff, the agreement is $2\times10^{-6}$ for
the lower zero (slope $-0.2571$ against the predicted $-0.2572$) and $1.3\times10^{-5}$ for the upper one. After
extrapolation the upper endpoint is $0.38481$ against $0.38482$. The two three-photon dark points are thus the
continuations of the two Rolle zeros of the static third-order response.

\paragraph{Two-colour dark line.} With $\omega_{1,2}=x m_1,(1-x)m_1$,
\begin{equation}
  G_x=\tfrac12\sum_n X_{1n}X_{n0}\Big[\frac{1}{E_n-\omega_1}+\frac{1}{E_n-\omega_2}\Big],\qquad
  D_x=\frac{F_1(X_{11}-X_{00})\,m_1}{2\omega_1\omega_2}.
\end{equation}
This is invariant under $M\to M-c$ for every $x$; the monochromatic amplitude is invariant only at $\Omega=m_1/2$.
Since $D_x\propto1/x$ while the spectral remainder $T_x$ stays finite, the zero moves to $\eta_{\min}$ as $x\to0$:
\begin{equation}
  \eta^*(x)-\eta_{\min}\simeq-2x(1-x)\,\frac{m_1T_x}{F_1m_1''}.
\end{equation}
At finite cutoff the endpoint is the zero of $X_{11}-X_{00}$, which differs from the minimum of the truncated mass by
$1.6\times10^{-3}$ ($R=4$, $\ell=20$); the difference shrinks with $\ell$. Per cutoff, the predicted and actual offsets
at $x=0.01$ agree to $0.05\%$ at $R=3$ and $4$. After extrapolation ($R=3$) the slope is $-0.1065$, and at $x=0.01$
the actual offset is $-1.0527\times10^{-3}$ against the predicted $-1.0543\times10^{-3}$. The line ($R=4$) runs
$0.2969$ ($x=0.01$), $0.2949$ ($0.03$), $0.2886$ ($0.1$), $0.2793$ ($0.25$), $0.2737$ ($0.5$), with one crossing at
every $x$.

\paragraph{Summary of the zero structure.} The three special points are ordered as
$\eta_s=0.2004<\eta^*=0.2737<\eta_{\min}=0.2980$. The dark point is where two zero lines meet: the second-harmonic
line rises from $\eta_s$, and the two-colour line descends from $\eta_{\min}$. The lines are shown in Fig.~2 of the main text.
\section{Robustness of the dark point}\label{sec:robust}

\subsection{Reality and simplicity of the zero}
For the Ising chain, $H$ and the drive operator are real in the $\sigma^z$ basis. In the continuum, the TFFSA basis
makes them real matrices after the rephasing of Sec.~\ref{sec:tffsa}. Complex conjugation $K$ is an antiunitary symmetry,
so the nondegenerate eigenstates can be chosen real. We fix the phase of $|A_1\rangle$ by $\langle A_1|M|0\rangle>0$.
The zero of $G$ does not depend on this choice. In spectral form,
\begin{equation}
  G(\eta,\Omega)=\sum_n\frac{\langle A_1|M|n\rangle\langle n|M|0\rangle}{\Delta_n},\qquad \Delta_n=E_n-E_0-\Omega .
  \label{eq:Gspec}
\end{equation}
For $n\ge1$, $E_n-E_0\ge m_1$; for $n=0$, $\Delta_0=-\Omega$. So $G$ is real and analytic on $0<\Omega<m_1$.
The slope is $\partial_\eta\mathcal A|_{\eta^*}=129.42(1)$ at $R=3$ and $129.81(4)$ at $R=6$ (TFFSA, cutoff
extrapolated), so the zero is simple, and the slope is nearly independent of volume.

\subsection{Perturbations that preserve reality}
Let $\mathcal A(\eta,\lambda)$ be real and $C^1$ near $(\eta^*,0)$. Then the zero continues as
\begin{equation}
  \eta^*(\lambda)=\eta^*-\lambda\,\frac{\partial_\lambda\mathcal A}{\partial_\eta\mathcal A}\bigg|_{\eta^*,0}+O(\lambda^2).
\end{equation}
This holds as long as $|\lambda\,\partial_\lambda\mathcal A|$ is small compared with
$|\partial_\eta\mathcal A|\,\delta\eta_{\rm gap}$, where $\delta\eta_{\rm gap}$ is the distance to the next sign change
of $\mathcal A$. No other sign change occurs on the scanned interval $0.20\le\eta\le0.34$ at any volume.

\begin{figure}[t]
  \includegraphics[width=\columnwidth]{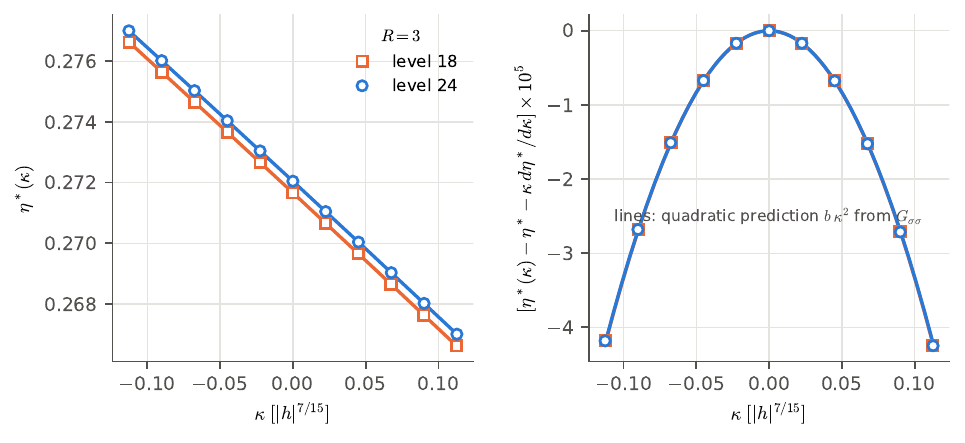}
  \caption{Zero line for the drive $\int\!\varepsilon+\kappa\!\int\!\sigma$ at $R=3$ (TFFSA levels 18 and 24).
  Left: $\eta^*(\kappa)$; lines are $\eta^*+\kappa\,d\eta^*/d\kappa+b\kappa^2$ with the slope from $S_\kappa$ and the
  curvature $b$ predicted from $G_{\sigma\sigma}$ and the $\eta$-derivatives. Right: deviation from the linear term.}
  \label{fig:R1}
\end{figure}

\paragraph{Drive admixture.}
A realistic modulation couples to $M_\kappa=\int\!\varepsilon+\kappa\!\int\!\sigma$, with $\kappa$ in units of
$|h|^{7/15}$. Equation~\eqref{eq:Gspec} is bilinear in the drive, so
\begin{equation}
  G_\kappa=G_{\varepsilon\varepsilon}+\kappa\,S_\kappa+\kappa^2G_{\sigma\sigma},\qquad
  S_\kappa=G_{\varepsilon\sigma}+G_{\sigma\varepsilon},\qquad
  G_{XY}=\sum_n\frac{\langle A_1|X|n\rangle\langle n|Y|0\rangle}{\Delta_n}.
\end{equation}
This holds exactly. Under $\int\!\sigma\to\int\!\sigma-c$, the cross terms $G_{\varepsilon\sigma}$ and $G_{\sigma\varepsilon}$
shift by $\pm c\,X_{10}/\Omega$, so only their sum $S_\kappa$ is physical. We find
\begin{itemize}
  \item $R=3$: $S_\kappa=5.650(2)$, $G_{\sigma\sigma}=-1.3405(1)$;
  \item $R=6$: $S_\kappa=7.986(1)$.
\end{itemize}
This gives $d\eta^*/d\kappa|_0=-S_\kappa/\partial_\eta G_{\varepsilon\varepsilon}=-0.04407(1)$ at $R=3$ and
$-0.0439(1)$ at $R=6$ (the families F1, F5; Fx at $R=6$ runs to its exponent bound). We quote $-0.0440(2)$.
The zero line $\eta^*(\kappa)$ for $|\kappa|\le0.11$ (Fig.~\ref{fig:R1}) follows the exact quadratic form: its fitted
curvature agrees with the prediction from $G_{\sigma\sigma}$ to $1.5\times10^{-5}$ relative.
For the chain driven by $\delta h_x\cos\Omega t$ together with $\delta h_z\cos\Omega t$, the dictionary of Sec.~\ref{sec:lat}
($\tau=(h_x-1)/\pi v$, $h=h_z\sqrt{A_c}/v$) gives
\begin{equation}
  \kappa=\frac{\pi\sqrt{A_c}\;\delta h_z/\delta h_x}{(h_z\sqrt{A_c}/v)^{7/15}}
  =(8.2,\;11.3,\;15.6)\,\frac{\delta h_z}{\delta h_x}\quad\text{at } h_z=(0.2,\;0.1,\;0.05).
\end{equation}

\paragraph{Finite pulse duration.} The shift $\delta\eta^*=c_s(m_1s)^{-2}$, $c_s=0.0419(1)$, is derived and checked
against direct time evolution in Sec.~\ref{sec:pul}.

\paragraph{Lattice corrections.}
At fixed $R$ the lattice zero approaches the continuum with leading correction $\propto h_z^{8/15}\propto am_1$. This
is the order expected from nonlinear scaling fields, $O(h_x-1)$. Describing all eight lattice spacings requires three
or four correction powers (Sec.~\ref{sec:cont}). Single- or two-power fits are inadequate.

\subsection{Losses}
\begin{figure}[t]
  \includegraphics[width=\columnwidth]{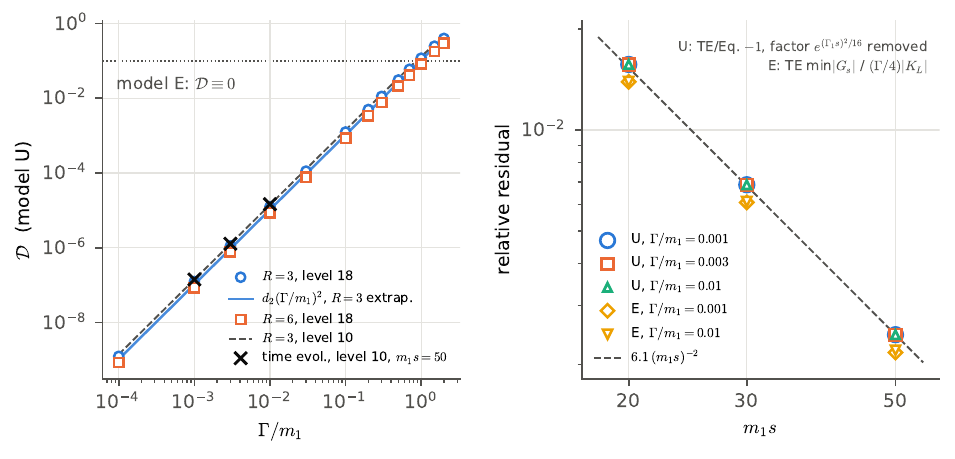}
  \caption{Losses, Eq.~\eqref{eq:Gloss}, uniform widths (model U). Left: dip depth $\mathcal D(\Gamma)$ at $R=3$ and 6
  (highest spectral levels; points), the leading order $d_2(\Gamma/m_1)^2$ with the cutoff-extrapolated $d_2$ (lines),
  and direct non-Hermitian time evolution ($R=3$, level 10, $m_1s=50$; crosses). For $\Gamma_n\propto E_n-E_0$
  (model E), $G_\Gamma=G/(1-i\Gamma/2m_1)$ and $\mathcal D=0$. Right: time evolution vs Eq.~\eqref{eq:Gloss} at the same
  truncation. After the common factor $e^{(\Gamma_1s)^2/16}$, which cancels in $\mathcal D$, the residual is
  $6.1\,(m_1s)^{-2}$, independent of $\Gamma$; for model E the time-evolution dip is
  $5.5\,(m_1s)^{-2}$ times the model-U value.}
  \label{fig:R4}
\end{figure}

Decay or dephasing breaks the antiunitary symmetry. We model it by no-jump evolution with
$H_{\rm eff}=H-\tfrac{i}{2}\sum_{n\ge1}\Gamma_n|n\rangle\langle n|$ ($\Gamma_0=0$), and expand the amplitude of $A_1$ after
the pulse to second order in the drive. The final state itself decays during the pulse, so the time integral weights
early times by $e^{\Gamma_1t/2}$. Integrating the adiabatic correction by parts, $\int\! ff'e^{\Gamma_1t/2}=
-\tfrac{\Gamma_1}{4}\int\! f^2e^{\Gamma_1t/2}$, which holds for any envelope. This effectively makes the two-photon
frequency complex, $\Omega\to\tilde\Omega=\tilde E_1/2$ with $\tilde E_n=E_n-i\Gamma_n/2$:
\begin{equation}
  G_\Gamma=\sum_n\frac{X_{1n}X_{n0}}{\Delta_n-i\Gamma_n/2+i\Gamma_1/4},\qquad X_{mn}=\langle m|M|n\rangle .
  \label{eq:Gloss}
\end{equation}
The $n=0$ and $n=1$ denominators are exact negatives of each other, $-\tilde\Omega$ and $\tilde E_1-\tilde\Omega$.
So $G_\Gamma$ is invariant under $M\to M-c$, as it must be, because a constant part of $M$ only produces a phase.
It is also intensive. The naive substitution $\Delta_n\to\Delta_n-i\Gamma_n/2$ lacks the $+i\Gamma_1/4$ shift, violates
this invariance, and gives a spurious imaginary part $\propto\langle0|M|0\rangle\propto L$.
Equation~\eqref{eq:Gloss} reproduces direct non-Hermitian time evolution (Fig.~\ref{fig:R4}). To leading order,
\begin{equation}
  \operatorname{Im}G=\sum_{n\ge1}\Big(\frac{\Gamma_n}{2}-\frac{\Gamma_1}{4}\Big)\frac{X_{1n}X_{n0}}{\Delta_n^2}
  -\frac{\Gamma_1}{4}\,\frac{X_{10}X_{00}}{\Omega^2}
  \;\xrightarrow{\;\Gamma_n=\Gamma\;}\;
  \frac{\Gamma}{4}\Big[\partial_\Omega G-\frac{2X_{10}X_{00}}{\Omega^2}\Big].
\end{equation}
Here the bracket is intensive: the extensive parts of $X_{00}$ and $X_{11}$ cancel. Lindblad jump terms would add
incoherent feeding of $A_1$ from higher states, which are only virtually populated. That contribution is of higher
order and is neglected.
$\operatorname{Re}G$ still has a simple zero near $\eta^*$, while $\operatorname{Im}G$ is smooth there. Hence
$\min_\eta|G_\Gamma|=|\operatorname{Im}G(\eta^*)|+O(\Gamma^2)$. The suppression of the resonant $A_1$ population at
the dip, relative to $\eta_{\rm ref}=0.25$, is
\begin{equation}
  \mathcal D(\Gamma)=\frac{|\operatorname{Im}G(\eta^*)|^2}{|G(\eta_{\rm ref})|^2}=0.105\,(\Gamma/m_1)^2 ,  %
\end{equation}
checked against direct non-Hermitian time evolution (Fig.~\ref{fig:R4}). Here $\min_\eta|\mathcal A|=0.994(2)\,
\Gamma/m_1$ at $R=3$ and $\approx1.02\,\Gamma/m_1$ at $R=6$, so the dip depth is intensive. With $\partial_\eta\mathcal A
\simeq130$, the dip corresponds to a detuning $|\delta\eta|\simeq0.008\,\Gamma/m_1$.

\paragraph{Energy-proportional widths.}
If $\Gamma_n=\gamma\,(E_n-E_0)$ for all $n$, then $\Gamma_1=\gamma m_1$ and, with $\Omega=m_1/2$, every denominator in
Eq.~\eqref{eq:Gloss} factorizes:
$\Delta_n-i\Gamma_n/2+i\Gamma_1/4=(1-i\gamma/2)(E_n-E_0-\Omega)$.
Hence $G_\Gamma=G/(1-i\gamma/2)$ exactly. A complex prefactor cannot remove the zero, so the dark point survives with
$\mathcal D=0$. In general, writing $\delta\Gamma_n=\Gamma_n-\Gamma_1(E_n-E_0)/m_1$ (so $\delta\Gamma_0=\delta\Gamma_1=0$),
the leading-order result above becomes
\begin{equation}
  \operatorname{Im}G=\frac{\Gamma_1}{2m_1}\,G+\sum_{n\ge2}\frac{\delta\Gamma_n}{2}\,\frac{X_{1n}X_{n0}}{\Delta_n^2},
  \qquad
  \operatorname{Im}G(\eta^*)=\sum_{n\ge2}\frac{\delta\Gamma_n}{2}\,\frac{X_{1n}X_{n0}}{\Delta_n^2}.
\end{equation}
So the dip depth measures only the non-proportional part of the widths of the higher states. Uniform widths (model U)
are the generic case with a nonzero dip. For a finite pulse the factorization holds only up to $O((m_1s)^{-2})$ terms
(Fig.~\ref{fig:R4}).

\section{Consolidated uncertainty budget}
\label{sec:budget}
The sources below are kept separate and are not combined into a single number. Table~\ref{tab:budgetSM} summarizes them.

\emph{Lattice (MPS+ED), finite volume $R=6$.}
\begin{enumerate}
\item \textbf{Bond dimension.} Root shift between the two largest $\chi$: $\le1.2\times10^{-7}$ in $\eta$ (largest at $N=70$; $7\times10^{-8}$ at $N=101$).
\item \textbf{Solver and state identification.} ED--MPS agreement $\lesssim10^{-8}$ in $g_2$; adjoint$-$direct $\le3\times10^{-6}$ in $g_2$ ($\lesssim10^{-7}$ in $\eta$); $|\langle T\rangle-1|\le10^{-11}$.
\item \textbf{Finite-size interpolation to $R=6$.} $\le10^{-7}$ (quadratic vs linear; single-$N$ points: $3|\Delta R|\times10^{-6}$).
\item \textbf{Lattice spacing ($h_z\to0$).} Families E, G, H, J and floors $10^{-6}$--$10^{-5}$: $[0.27374,0.27378]$, i.e.\ $\pm3\times10^{-5}$. Omitted-power variants with $\chi^2/{\rm dof}<3$: $[0.27373,0.27383]$. Conservative: $\pm1\times10^{-4}$ (not a rigorous bound).
\item \textbf{Infinite volume.} Plateau of the raw lattice zero from $R=5.8$ to $9.95$: $<10^{-6}$ at $h_z=0.05$. The inference $\etas_\infty=\etas(6)$ assumes the plateau persists at $h_z\to0$.
\end{enumerate}

\emph{TFFSA (Secs.~\ref{sec:tffsa}, \ref{sec:xcheck}).}
\begin{enumerate}
\setcounter{enumi}{5}
\item \textbf{Cutoff extrapolation.} Band of the adequate fits (families F1, F4, F5, Fx; $\ell_{\min}\in\{10,13,16\}$):
width $7.4\times10^{-5}$ at $R=3$, $1.5\times10^{-4}$ at $R=4$, $3.0\times10^{-4}$ at $R=5$ and $5.2\times10^{-4}$ at $R=6$
($\ell\le28$). Root, eigensolver and MINRES errors ($\le10^{-10}$ in $\eta$) are negligible against the band.
\item \textbf{Family spread at $R=6$.} F4 $0.273608$--$0.273633$ to Fx $0.27397$--$0.27413$; F1 and F5 lie in
$0.273702$--$0.273755$. This spread is the systematic of the $R=6$ extrapolation; the crossover to the asymptotic
$E_{\rm cut}^{-1}$ regime is still in progress at $\ell=28$.
\item \textbf{Margins at $R=6$.} The band overlaps the lattice interval $[0.27373,0.27383]$ by $1.0\times10^{-4}$ and
lies $1.68\times10^{-4}$ below the TCSA interval $[0.27430,0.27562]$.
\item \textbf{Volume.} $R\le6$ only; $R=8$, 10 excluded by the convergence criterion.
\end{enumerate}

\emph{Normalization and conversion.} $C=0.25891255$ and the volume conversion are fixed analytically (Sec.~\ref{sec:lat}).
The lattice/TFFSA ratios of the ingredients extrapolate to unity within $1$--$3\%$ ($X_{10}$ $0.9904(11)$, $\Omega$
$0.996(8)$, $\partial_\tau m_1$ $0.973(21)$ at $N=24$; Sec.~\ref{sec:lat}).

\emph{Decomposition} (Sec.~\ref{sec:mech}). $D(\etas)=-T(\etas)$ to $\pm0.004$ at $R=3$, 4 (cutoff band); $T$ itself has
no adequate extrapolation at $R\ge5$. $\eta_{\min}=0.2969361(2)$, $0.2980000(12)$ at $R=3$, 4. It does not enter $\etas$.

\emph{Pulses.} Location of the pulse minimum converged to $3\times10^{-7}$ in time step ($T_\Omega/40$--$T_\Omega/320$; $T_\Omega/80$--$T_\Omega/320$ agree to $<3\times10^{-8}$) and to $9\times10^{-7}$ in the integration window; unresolved residuals are upper bounds set by numerical floors ($10^{-18}$--$10^{-17}$ in absolute population).

\begin{table*}[t]
\caption{Consolidated uncertainty budget. Entries are not combined.}
\label{tab:budgetSM}
\begin{ruledtabular}
\fittab{\begin{tabular}{lll}
quantity & source & size\\ \hline
$\etas(R=6)$, lattice & bond dimension & $\le1.2\times10^{-7}$\\
 & finite-size interpolation & $\le10^{-7}$\\
 & ED--MPS / solver & $\lesssim10^{-7}$\\
 & continuum extrapolation (families, floors) & $\pm3\times10^{-5}$\\
 & omitted powers ($\chi^2/{\rm dof}<3$) & $[-3,+7]\times10^{-5}$\\
 & quoted (conservative, not rigorous) & $\pm1\times10^{-4}$\\
$\etas_\infty$, lattice & volume plateau $R=5.8$--$9.95$ & $<10^{-6}$ (at $h_z=0.05$; assumed at $h_z\to0$)\\
$\etas(R)$, TFFSA & cutoff band (adequate fits) & $7.4\times10^{-5}$ ($R=3$) -- $5.2\times10^{-4}$ ($R=6$, $\ell\le28$)\\
 & family spread at $R=6$ & F4 $0.27361$ to Fx $0.27413$\\
TFFSA vs lattice, $R=6$ & overlap margin & $+1.0\times10^{-4}$\\
TFFSA vs TCSA, $R=6$ & separation & $1.68\times10^{-4}$ (disjoint)\\
decomposition & $D(\etas)=-T(\etas)$ & $\pm0.004$ ($R=3$, 4)\\
$\eta_{\min}$ & cutoff band & $\pm2\times10^{-7}$ ($R=3$), $\pm1.2\times10^{-6}$ ($R=4$)\\
\end{tabular}}
\end{ruledtabular}
\end{table*}
\section{Finite-pulse propagation and numerical convergence}
\label{sec:pul}
\emph{Method.} K=0 (and reflection) sector of rings $N=16,18,20$ (dimensions $2\times10^3$--$2.7\times10^4$); $H(t)=H_0-\lambda(t)X$, $\lambda=A_pf(t)\cos[\Omega(t-t_0)]$, $f=\exp[-(t-t_0)^2/2s^2]$, $t\in[0,2t_0]$, $t_0=Ws$ ($W=5$). We use midpoint (second-order Magnus) steps $\exp[-\ii\,\delta t\,H(t+\delta t/2)]$ via Krylov exponentials, with $\delta t=T_\Omega/80$. Observables:
\begin{itemize}
\item the complex amplitude $c_1=(a_1/a_0)\ee^{\ii m_1t_0}$;
\item populations of the six lowest states;
\item the post-pulse oscillation amplitude at $m_1$, $2|a_0a_1||O_{10}|$, for $O=X,Z$;
\item the RMS over 400 time units of the post-pulse signal $\langle0|O|\phi(t)\rangle$ of all other states, $\phi=\psi-a_0|0\rangle-a_1|1\rangle$;
\item the in-pulse $2\Omega$ component of $\langle O\rangle(t)$, weighted by $f^2$.
\end{itemize}

\emph{Perturbation theory.} At second order $c_1=\ii\frac{A_p^2}{4}G_{\rm eff}(\omega)\int f^2\ee^{\ii(m_1-2\omega)t}$. Here $G_{\rm eff}$ uses $X-X_{00}$, because the constant part of $X$ only produces a global phase; at $\omega=m_1/2$, $G_{\rm eff}=G$. For a detuned carrier, the two absorbed spectral components must sum to $m_1$, and the product of envelope spectra peaks at $m_1/2$. Hence the amplitude is $G(m_1/2)$ for any carrier, up to a bandwidth correction $\propto G''/s^2$. A unit test checks the exact dynamics against this formula to $2\%$ at $N=8$.

\emph{Derivation and domain of validity.} With $V(t)=-\lambda(t)X$ and $\cos\Omega t=\frac12(\ee^{\ii\Omega t}+\ee^{-\ii\Omega t})$, second-order time-dependent perturbation theory gives $c_1=(-\ii)^2\sum_n\int\dd t\,\ee^{\ii(E_1-E_n)t}V_{1n}(t)\int^t\dd t'\,\ee^{\ii(E_n-E_0)t'}V_{n0}(t')$. Keeping the two absorptive components (factor $A_p^2/4$) and integrating the inner integral by parts, $\int^t\dd t' f(t')\ee^{\ii(E_n-E_0-\Omega)t'}=f(t)\ee^{\ii(E_n-E_0-\Omega)t}/[\ii(E_n-E_0-\Omega)]+O(f'/\Delta_n^2)$, yields $c_1=\ii\frac{A_p^2}{4}G\int\dd t\,f^2\ee^{\ii(m_1-2\Omega)t}=\ii\frac{A_p^2}{4}G\sqrt\pi s\,\ee^{-(m_1-2\Omega)^2s^2/4}$, with $G=\sum_nX_{1n}X_{n0}/(E_n-E_0-\Omega)$. The $O(f')$ term integrates to zero against $f$ at resonance, so the leading correction is $O[(\Delta_ns)^{-2}]$, where $\Delta_n=|E_n-E_0-\Omega|\ge m_1/2$ (the smallest value occurs for the vacuum and for $A_1$ as intermediate states); this is the $(m_1s)^{-2}$ correction quoted in the main text and the origin of the bandwidth term $\propto G''/s^2$ in the shift law. Terms with one absorbed and one emitted quantum are off-shell by $m_1$ and suppressed by $\ee^{-m_1^2s^2/4}$. The expression is valid for weak drive: the next order, $O(A_p^4)$ in $c_1$, produces the ac Stark shift $bA_p^2$ of the zero and the departure of exact/PT from unity at $A_p\gtrsim0.06$ (table below). Dimensions: $A_p$ has the dimension of the coupling $\tau$ (mass), $M$ is dimensionless, $G$ has dimension mass$^{-1}$, so $A_p^2Gs$ is dimensionless.

\emph{Minimum.} $c_1(h_x)$ is fitted linearly (real and imaginary parts) on a 5-point grid of half-width $\ge2\times10^{-4}$ in $h_x$. The minimum $P_{\min}$ is the distance of this complex line from the origin. It is reported as resolved only if a quadratic fit agrees within a factor 3; otherwise $\max(P_{\min}^{\rm lin},P_{\min}^{\rm quad})$ is an upper bound.

\emph{Observables exactly at the fitted minimum.} In the original analysis the observables other than $P_1$ and the post-pulse line at $m_1$ (in-pulse $2\Omega$ polarization, post-pulse signal of other states, populations of other levels) were taken at the grid point nearest to the fitted minimum, up to $5\times10^{-5}$ away in $h_x$. We reran the eight amplitude cases ($N=16$, $s=3$ periods, $\omega=m_1/2$) exactly at the fitted $h_x^{\min}$ with the unchanged propagation code (\texttt{crosschecks/revision/scripts/r10\_pulses\_at\_min.py}, \texttt{r11\_pulse\_min\_compare.py}). The in-pulse $2\Omega$ polarization ratios ($X$: $0.281$--$0.367$; $Z$: $0.0366$--$0.0435$), the other-state signal and $P_2$ change by $<0.2\%$ for $A_p\le0.08$ and by $\le5\%$ at $A_p=0.12$; the conclusions are unaffected. The population evaluated directly at the fitted minimum is a strict upper bound on the true minimum. For $A_p\le0.04$ it is $P_1/P_1^{\rm far}=3.5$--$3.8\times10^{-13}$, set by the $\sim10^{-8}$ precision of the fitted $h_x^{\min}$; we therefore quote $P_{\min}/P_1^{\rm far}\lesssim4\times10^{-13}$ for these amplitudes (the linear-fit bound alone gave $1.7\times10^{-13}$ at $A_p=0.02$). For the resolved cases the direct value is $1.3$--$3$ times the linear-fit value: $P_{\min}/P_1^{\rm far}=(1.6$--$4.8)\times10^{-12}$, $(3.3$--$6.5)\times10^{-11}$ and $(5.1$--$6.7)\times10^{-9}$ at $A_p=0.06$, $0.08$ and $0.12$.

\emph{Numerical controls} ($A_p=0.01,0.02$; $N=16$):
\begin{itemize}
\item time steps $T_\Omega/40,80,160,320$ move the location of the minimum by $\le3\times10^{-7}$ in $\eta$ ($T_\Omega/80$--$T_\Omega/320$ agree to $<3\times10^{-8}$);
\item window $W=7$ instead of $5$: $9\times10^{-7}$;
\item eigensolver tolerance $10^{-9}$ instead of $10^{-12}$ raises the unresolved bound from $10^{-18}$ to $10^{-17}$;
\item the norm drift is $\le2\times10^{-12}$;
\item for a red-detuned carrier, $W=5,6,7$ give the same resolved residual ($2.1\times10^{-17}$), so pulse truncation is not its origin.
\end{itemize}

\emph{Results} ($N=16$, $h_z=0.1$; $\Delta\eta$ relative to the static zero $\eta=0.259206$ of this ring, a raw lattice value):

\begin{tabular}{lccccc}
$A_p$ & $\Delta\eta$ & $P_1^{\rm far}$ ($h_x=1.27$) & exact/PT (far) & $P_{\min}$ & $P_2$ at min.\\ \hline
0.005 & $3.9\times10^{-5}$ & $3.0\times10^{-8}$ & 1.003 & $<3\times10^{-19}$ & $2\times10^{-16}$\\
0.01 & $4.5\times10^{-5}$ & $4.8\times10^{-7}$ & 1.003 & $<6\times10^{-19}$ & $2\times10^{-15}$\\
0.02 & $6.7\times10^{-5}$ & $7.6\times10^{-6}$ & 1.003 & $<1.3\times10^{-18}$ & $1.4\times10^{-13}$\\
0.03 & $1.0\times10^{-4}$ & $3.9\times10^{-5}$ & 1.002 & $<3\times10^{-16}$ & $3\times10^{-12}$\\
0.04 & $1.5\times10^{-4}$ & $1.2\times10^{-4}$ & 0.997 & $<9\times10^{-16}$ & $3\times10^{-11}$\\
0.06 & $2.9\times10^{-4}$ & $6.1\times10^{-4}$ & 0.970 & $9.9\times10^{-16}$ & $1.1\times10^{-9}$\\
0.08 & $5.0\times10^{-4}$ & $1.9\times10^{-3}$ & 0.896 & $6.1\times10^{-14}$ & $1.7\times10^{-8}$\\
0.12 & $1.2\times10^{-3}$ & $7.6\times10^{-3}$ & 0.516 & $3.8\times10^{-11}$ & $1.1\times10^{-6}$
\end{tabular}

\noindent The shift fit over 15 $(A_p,s)$ combinations is $\Delta\eta=3.5\times10^{-5}(3T_\Omega/s)^2+0.077A_p^2$ (rms $1.1\times10^{-5}$). With a constant, $3.9\times10^{-5}$, $0.077$, $-8\times10^{-6}$; with a cross term $A_p^2/s^2$, its coefficient is consistent with zero at this precision. Durations of $1.5$--$6$ periods at $A_p=0.02$ and $0.04$ give resolved residuals only for $1.5$--$2$ periods: $A_p=0.04$: $4.0\times10^{-15}$ ($1.5$), $9.9\times10^{-16}$ ($2$); $A_p=0.02$: $2.5\times10^{-19}$ ($2$). Detuning (for $s=1.5$ periods and $\delta\omega/\omega=-10\ldots+10\%$) gives $\Delta\eta=1.86,1.74,1.77,1.88,1.96,2.10,2.27\times10^{-4}$. Finite size at $A_p=0.02$ ($0.04$): $N=16$: $6.67$ ($15.1$)$\times10^{-5}$; $N=18$: $6.51$ ($14.1$)$\times10^{-5}$; $N=20$: $6.44\times10^{-5}$. The static zero itself moves from $0.25921$ ($N=16$) to $0.25981$ ($18$) and $0.26001$ ($20$), a finite-size and lattice effect of the static amplitude studied in Sec.~\ref{sec:lat}. The in-pulse $2\Omega$ polarization at the fitted minimum relative to $h_x=1.27$ is $0.28$--$0.37$ in $X$ and $0.037$--$0.043$ in $Z$ for $A_p=0.005$--$0.12$ (reruns above).

\begin{figure}[h]
  \includegraphics[width=\columnwidth]{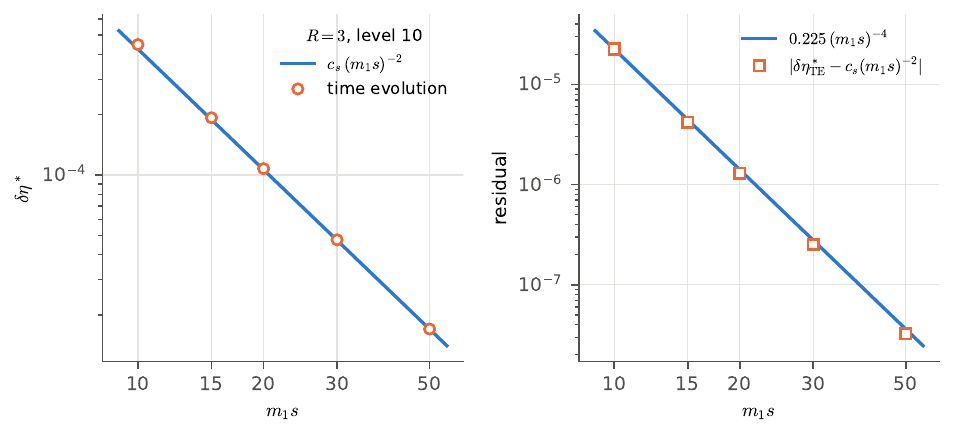}
  \caption{Finite-pulse shift of the zero, $R=3$, TFFSA level 10. Left: direct time evolution (points) and
  $c_s(m_1s)^{-2}$ with $c_s$ at the same truncation. Right: the residual, $\propto(m_1s)^{-4}$.}
  \label{fig:R2}
\end{figure}

\emph{Continuum coefficient of the bandwidth term.}
The bandwidth term of Eq.~(7) of the main text has a continuum counterpart. For the Gaussian pulse of
Eq.~(2) of the main text, at two-photon resonance the second-order amplitude averages $G(\omega)$
over a Gaussian weight of variance $1/(2s^2)$ centred at $\Omega=m_1/2$, so
\begin{equation}
  \delta\eta^*(s)=-\frac{\partial_\Omega^2G}{4s^2\,\partial_\eta G}\bigg|_{\eta^*}=c_s\,(m_1s)^{-2},\qquad
  c_s=0.0419(1)\ \ (R=3).
\end{equation}
Direct time evolution at $R=3$ (TFFSA level 10, $m_1s=10$--$50$) confirms the leading term. The residual scales as
$(m_1s)^{-4}$ (local exponents $4.16\to4.01$), and at $m_1s=50$ the formula is accurate to $2\times10^{-3}$ relative
(Fig.~\ref{fig:R2}). At $R=6$, $c_s$ lies in $[0.040,0.043]$ but no extrapolation family is adequate.
The lattice coefficient of Eq.~(7), $a(3T_\Omega)^2$, corresponds to $c_s\approx0.050$ at $N=16$, $h_z=0.1$ ($R\approx2.9$), 19\% above the continuum value at $R=3$ (the continuum $c_s$ changes by less than 5\% between $R=3$ and 6;
Sec.~\ref{sec:robust}).
The lattice shift was not extrapolated to $h_z\to0$, so this difference includes the lattice-spacing corrections at $h_z=0.1$.

\emph{Carrier detuning.} Detuning the carrier by $\pm5\%$ ($s=3$) or
$\pm10\%$ ($s=1.5$ periods) changes the shift by at most $4\times10^{-5}$, as expected from Eq.~(2)
of the main text. The resolved residuals at $A_p\ge0.06$ are given in the paragraph \emph{Observables exactly at the fitted minimum} above.
\section{Reproducibility and data availability}
\label{sec:repro}
All code, frozen numerical results, pre-registered analysis plans and evaluation logs are openly available
\cite{IsingDarkPointData} (Zenodo, doi:10.5281/zenodo.25567397,
release \texttt{v1.0-submission}). The repository is a snapshot of the final state of the development trees. Each
analysis stage was frozen before the next was specified. \texttt{PROVENANCE.md} lists, for each stage, the original freeze
tag and commit and the SHA-256 checksums of its results; they can be verified with \texttt{tools/verify.py}.
\texttt{REPRODUCE.md} maps every figure, table and quoted number to the script and file that produce it, and
\texttt{tools/check\_numbers.py} compares each quoted number with its file. Paths below are relative to the repository root.

Environment: Python 3.8.10, NumPy 1.24.4, SciPy 1.10.1 (Linux; pinned in \texttt{environment.yml}). Every number in the
manuscripts is read from, or computed directly from, a result file produced by a hashed script; none was adjusted by hand. Every TFFSA evaluation is
logged in \texttt{results/evals.jsonl}.
\begin{itemize}
\item \textbf{Lattice: MPS and ED} (\texttt{crosschecks/mps/scripts/}, \texttt{crosschecks/scripts/}, results in
\texttt{crosschecks/results/} and \texttt{crosschecks/mps/results/}): \texttt{mpslib.py}, \texttt{mpsg2.py} (library);
\texttt{m00\_ed\_reference.py}, \texttt{m01\_validate.py} (validation); \texttt{m02\_root.py hz N chi chi\_check} (zeros);
\texttt{m03\_fixedR.py R} (interpolation to fixed $R$); \texttt{m04\_summary.py}; ED zeros (\texttt{s15\_lattice\_roots.py}).
The conversion constants of Sec.~\ref{sec:lat} are evaluated by \texttt{crosschecks/tcsa\_archived/scripts/s00\_conversion.py}
(\texttt{crosschecks/results/conversion.json}). Every MPS evaluation is logged in
\texttt{crosschecks/mps/results/evals\_mps.jsonl}; zeros in \texttt{roots\_mps.jsonl}, including the $N=101$,
$h_z=0.0125$ point. Continuum extrapolation diagnostics: \texttt{crosschecks/revision/scripts/r30\_fit\_diagnostics.py}.
The lattice cross-checks were not under the TFFSA freeze procedure; their checksums were computed at release
(27 November 2026, \texttt{results/RELEASE\_SHA256SUMS}).
\item \textbf{Pulses} (\texttt{crosschecks/final/scripts/}, \texttt{crosschecks/revision/scripts/}): \texttt{f60\_pulses.py},
\texttt{f61\_pulse\_analysis.py}, \texttt{r10\_pulses\_at\_min.py}, \texttt{r11\_pulse\_min\_compare.py}.
\item \textbf{TFFSA package} \texttt{tffsa/} (legs, basis, $\sigma$ elements, Hamiltonian and drive, amplitude; added after
Stage 8: \texttt{mech.py}, \texttt{robust.py}, \texttt{scaling.py}), with its test suite (\texttt{run\_tests.sh}) and the
pre-registered analysis plan with Amendments 1--7 (\texttt{analysis\_plan.md}); the stage specifications are in
\texttt{docs/analysis\_plans/}. The package is byte-identical from the Stage 6 freeze through Stage 8; later stages only
added the three modules (no line of the earlier modules changed).
\item \textbf{Freeze stages and checksums} (tags of the development repository, listed with their commits in
\texttt{PROVENANCE.md}): \texttt{stage6-freeze-final} (\texttt{results/stage6\_freeze.sha256},
\texttt{stage6\_freeze\_code.sha256}; comparison \texttt{stage7\_code.sha256}), \texttt{stage8-freeze}
(\texttt{stage8\_freeze.sha256}), \texttt{stage9-freeze} (\texttt{stage9\_freeze.sha256}), \texttt{stage10-freeze}
(\texttt{stage10\_freeze.sha256}), \texttt{stage11-freeze} (\texttt{stage11\_freeze.sha256}). The manifests are distributed
unchanged, and \texttt{tools/verify.py} rechecks them.
\item \textbf{TFFSA scripts per section} (\texttt{scripts/}). Sec.~\ref{sec:tffsa}, \ref{sec:xcheck}: \texttt{t40\_cutoff\_study.py},
\texttt{t41\_fits.py}, \texttt{t60\_production.py}, \texttt{t61\_tables.py}, \texttt{t80\_r6\_extend.py},
\texttt{t81\_r6\_analysis.py}, \texttt{t90\_compare.py}, \texttt{t91\_sm\_figure.py}; free-energy routes
\texttt{t11b\_literature.py}, \texttt{t11b\_routeT.py}. Sec.~\ref{sec:lat} (lattice/TFFSA ratios):
\texttt{t10c\_slope.py}, \texttt{t10c2\_gap.py}. Sec.~\ref{sec:cont} (data collapse): \texttt{t11d\_collapse.py},
\texttt{t11d\_post.py}. Sec.~\ref{sec:mech}: \texttt{t10a\_mass.py}, \texttt{t10b\_DT.py}, \texttt{t10b\_collect.py},
\texttt{t10d\_spectral.py}, \texttt{t10f\_binding.py}, \texttt{t10g\_mechanism.py}. Sec.~\ref{sec:scaling}:
\texttt{t11*\_*.py} (\texttt{t11\_assemble.py} collects \texttt{results/stage11\_scaling.json}; figures
\texttt{t11\_figures.py}). Sec.~\ref{sec:robust} and the continuum pulse coefficient in Sec.~\ref{sec:pul}:
\texttt{t92}--\texttt{t99}, \texttt{t9b}, \texttt{t9c}, \texttt{t9e\_figures.py}, \texttt{t9g\_modelE\_check.py}. Six frozen
files that read the lattice data are run through the compatibility layout \texttt{compat/} (\texttt{compat/README.md}).
\item \textbf{Figures}: \texttt{scripts/figures/m2\_figures.py} and \texttt{scripts/figures/x\_sm\_figure\_data.py}; the plotted
data of every figure are in \texttt{figures/data/}.
\item \textbf{TCSA} (\texttt{crosschecks/tcsa\_archived/}, with the TCSA package in \texttt{crosschecks/ising2/tcsa*.py} and
\texttt{crosschecks/legacy/tcsa\_pack/}): archived, not used apart from the conversion constants above. These files are kept
unchanged for the record of the earlier calculation mentioned in Sec.~\ref{sec:xcheck}.
\end{itemize}

\bibliographystyle{apsrev4-2}
\bibliography{refs_v2}